\documentclass{IEEEtran}
\usepackage{cite}
\usepackage{amssymb,amsfonts,amsmath}
\usepackage{algorithmic}
\usepackage{graphicx}
\usepackage{textcomp}
\usepackage{color}
\usepackage[hang]{subfigure}
\usepackage[table]{xcolor}
\usepackage{makecell} 
\usepackage{url}
\usepackage{placeins}
\usepackage{float}
\usepackage{hyperref}
\usepackage{tabularx,colortbl}
\usepackage{ifthen}
\usepackage{epsfig}
\usepackage{mathtools}
\usepackage{sidecap}
\usepackage{bm,upgreek}
\def\BibTeX{{\rm B\kern-.05em{\sc i\kern-.025em b}\kern-.08em
		T\kern-.1667em\lower.7ex\hbox{E}\kern-.125emX}}

\begin{document}
	\title{Ultrathin Broadband $\mathcal{P}\cdot\mathcal{T}\cdot\mathcal{D}$ Symmetric Surfaces}
	\author{Roee Geva and  
		Raphael Kastner,
		\IEEEmembership{Life Fellow, IEEE}
		{}\thanks{Submitted January 2027.

			This work was supported in part by the Israel Science Foundation (ISF) under contract 1173/24.
			
			The authors are with the School of Electrical Engineering, Tel Aviv University, Tel Aviv 69978, Israel.
			}}

	\maketitle

	%	\author[org1]{Roee Geva}
	%	\author[org1]{Raphael Kastner}
	%author[org2]{Third C. Author}
	
	% each address must have a unique identifier in the option field
	%\address[org2]{The Next Company, Neverland, WA 54321, USA (author@next.com)}

	%
	%\author{\IEEEauthorblockN{
			%\IEEEauthorblockA{
				%	School of Electrical Engineering, 
				%Tel Aviv University, 
				%Tel Aviv 69978, Israel\\
				%}}}
	
	\begin{abstract}
		
		Tailoring electromagnetic reflections and controlling their polarization states have been longstanding research objectives.
		$\mathcal{P}\cdot\mathcal{T}\cdot\mathcal{D}$ symmetric systems are known to exhibit nonreflections into certain controlled modes.
		Realization of such systems, however, may pose significant technological challenges due to the need to synthesize magnetic or electric-magnetic materials with prescribed constitutive parameters over a wide frequency range.
		In this work, we propose an ultrathin, subwavelength periodic array of rectangular magneto-dielectric strips separated by air gaps as an approximate $\mathcal{P}\cdot\mathcal{T}\cdot\mathcal{D}$-symmetric surface in the low-frequency regime, leveraging commercially available materials. An analytical homogenization model is developed to characterize the structure via effective electric and magnetic surface impedances, revealing the fundamental properties of $\mathcal{P}\cdot\mathcal{T}\cdot\mathcal{D}$ symmetric systems: bisymmetric transmission and polarization inversion upon reflection. The validity bounds and electromagnetic performance of the proposed framework are established analytically and validated via full-wave simulations. Finally, experimental measurements of a fabricated prototype across the 550-1400~MHz band demonstrate strong agreement with both analytical and numerical predictions.
		
	\end{abstract}

	%\IEEEpeerreviewmaketitle
	\section{Introduction}\label{sec:introduction}
	$\mathcal{P}\cdot\mathcal{T}\cdot\mathcal{D}$-symmetric systems remain unchanged under successive applications of parity, time reversal, and duality operator \cite{silveirinha}. These systems eliminate reflections into what is termed as the ``companion mode,'' such that possible reflections are diverted into its cross-polarized component \cite{polarization_paper}. Furthermore, it has been recently demonstrated that the helicity of the incident wave is preserved upon reflections and that transmission through such systems is inherently bi-symmetric \cite{Geva2026ICEAA}.  In contrast to reflections, the helicity of the transmitted wave is generally mixed, requiring another degree of geometrical symmetry for preservation. These properties make such systems attractive for applications that require control of polarizations and directions of reflections and transmissions. The theory of nonreflections and bi-symmetric transmission is essentially frequency-independent, limited only by the frequency response of the constitutive relationships. However, low-loss magnetic materials and metamaterials with wideband response remain a significant technological challenge
	\cite{tretyakov_general_summary,sivenpiper_2018,research_on_s_vrs_BW,Fluhler US patent_over_100precentBW,Thesis_very_wideband_elements,Non-uniform4,mu_10_epsilon12_at_1_5G,Hilbert2,side_CRR1,uniplanar_curved_fewprecents,Omega particle,multilayer_rcs_reduction,Transtech_fer50,limitations_on_mu,AMC_for_general_waveguides,Sievenpiper1999, Polemi2011,Silveirinha2008,tret}. 
	\begin{figure}[h!]
		\centering\includegraphics[width=.3\textwidth]{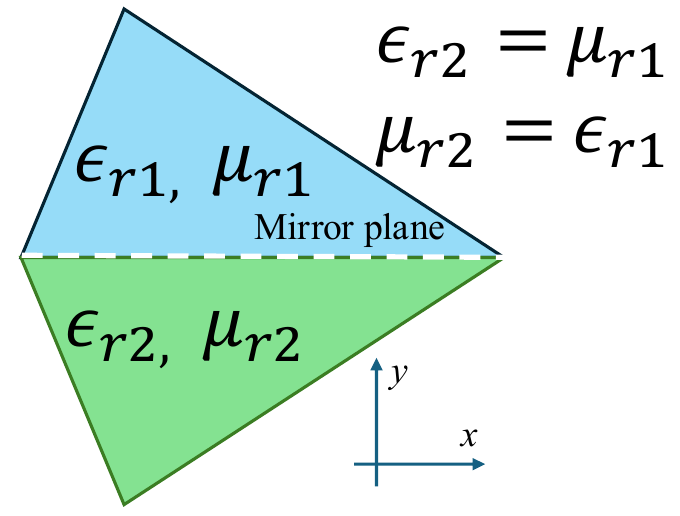}
		\caption{\label{fig:concept} A conceptual $\mathcal{P}\cdot\mathcal{T}\cdot\mathcal{D}$ surface \cite{silveirinha}. Two regions, marked in blue and green, are the mirror image and electromagnetic dual of each other. Any incident plane wave mode, defined by its direction of arrival and polarization, has a distinct companion mode  into which no reflection occurs \cite{polarization_paper}. The polarization of the reflected mode is then the corresponding cross-polarized component. The reflected polarization is oriented as the inversion of the incident polarization across the mirror plane. 
		}
	\end{figure}
	
	A conceptual $\mathcal{P}\cdot\mathcal{T}\cdot\mathcal{D}$-symmetric planar surface is shown in Fig.~\ref{fig:concept}. A symmetry (mirror) plane separates  two sides that are dual of each other. The surface is illuminated by incident plane wave modes, denoted $\mathbf{f}_n^\mathrm{inc}=(\mathbf{e}_n^\mathrm{inc},\mathbf{h}_n^\mathrm{inc})^T$.  Each mode is accompanied by a companion mode $ \widetilde{\mathbf{f}}_n$, into which no reflection occurs. These modes are defined as $ \widetilde{\mathbf{f}}_n=\widetilde{\mathcal{T}}\cdot\mathbf{f}_n^\mathrm{inc}$, 
	where $\widetilde{\mathcal{T}}=\mathcal{P}\cdot\mathcal{T}\cdot\mathcal{D}$ is the operator obtained under the composition of parity, time reversal, and duality operators. With the incorporation of the universal expressions for $\mathcal{T}$ and $\mathcal{D}$ \cite{silveirinha}, this operator reduces to
	\begin{equation}\label{eq;tildeTu}
		\widetilde{\mathcal{T}}=
		\begin{pmatrix}
			0&\eta_0\mathbf{V}\\
			-\eta_0^{-1}\mathbf{V}&0
		\end{pmatrix}	\mathcal{K}.
	\end{equation}
	Here, $\mathcal{K}$ is the complex conjugation operator, $\eta_0=\sqrt{\frac{\mu_0}{\epsilon_0}}$ and $\mathbf{V}$ is the inversion matrix that operates on the structure and the electric field. For the coordinates of Fig.~\ref{fig:concept}, it is
	\begin{equation}\label{eq:G_inverstion}
		\mathbf{V}
		=
		\begin{pmatrix}
			1&0&0\\
			0&-1&0\\
			0&0&1  
		\end{pmatrix}.
	\end{equation}

	Recently, in \cite{polarization_paper}, we applied this modal theory to polarization states. We showed that for the normal incidence case, the   $\widetilde{\mathbf{f}}_n$ modes would be co-polarized with  $\mathbf{f}_n^\mathrm{inc}$  for only two polarization states oriented at $45^0,135^0$ with respect to the mirror plane. These modes are termed as ``eigenpolarizations.'' For all modes, the net effect of $\widetilde{\mathcal{T}}$  was revealed as polarization inversion. 
	As a result, it was found  that a circularly polarized incident wave will be reflected with a reversed spin angular momentum, in contrast with conventional reflectors.  More generally, for any angle of incidence, the scattered field $\mathbf{E}^\mathrm{ref}$ of  such a surface appears  to be an inversion (mirror-symmetric) with respect to the incident wave polarization:	
	\begin{equation} \label{eqsm:sca}
		{{\bf{E}}^{\rm{ref}}} = {\bf{L}}\left( {{\bf{\widehat r}},{{{\bf{\widehat r}}}_i}} \right)\cdot {\bf{E}}_0^{\rm inc}\sim\mathbf{V}\cdot{\bf{E}}_0^{\rm inc},
	\end{equation}
	where ${\bf{L}}\left( {\bf{\widehat r}}, {\bf{\widehat r}}_i \right)$ is a matrix governing the directional properties of the scattered field, ${\bf{E}}^\mathrm{inc}$ is the incident field evaluated at the center of the object, ${{\bf{\widehat r}}}=-\mathbf{V}\cdot\widehat{\mathbf{r}}_i$ is the observation direction corresponding to the companion field, and ${{\bf{\widehat r}}}_i$ is the propagation direction of the incoming plane wave.

	A close look at \eqref{eqsm:sca} with \eqref{eq:G_inverstion} shows that for the normal incidence case, the reflection coefficients for the $\widehat{\mathbf{x}}$ and $\widehat{\mathbf{y}}$ states have the same magnitude with $180^0$ phase difference:
	\begin{equation}\label{eq:propto}
		\mathbf{E}^\mathrm{ref}=\mathbf{R}	\cdot\mathbf{E}_0^\mathrm{inc},\;\mathbf{R}=\begin{pmatrix}
			R&0\\
			0&-R
		\end{pmatrix}.
	\end{equation}
	where $|R|\le1$ is a scalar reflection coefficient.  This property is necessary for general $\mathcal{P}\cdot\mathcal{T}\cdot\mathcal{D}$-symmetric surfaces, but it is not sufficient. Adding the constitutive relationships constraint Eq.~(17) in \cite{silveirinha},
	\begin{equation}\label{eq:condtitutive}
		\boldsymbol{\upepsilon}_r=\mathbf{V}\cdot\boldsymbol{\upmu}_r^T\cdot\mathbf{V}.
	\end{equation}
	Makes  \eqref{eq:propto} and \eqref{eq:condtitutive} a sufficient set for ensuring the $\mathcal{P}\cdot\mathcal{T}\cdot\mathcal{D}$ symmetric character of a surface.
	
	In \cite{Geva2026ICEAA}, we demonstrated that  employing a model of homogenized surface polarizabilities while enforcing \eqref{eq:condtitutive} reveals the property of  the bisymmetric structure of the tensor $\mathbf{T}$. 
	\begin{equation}\label{eq:bi-sym}
		\mathbf{E}^\mathrm{tran}=\mathbf{T}\cdot\mathbf{E}_0^\mathrm{inc},\;\mathbf{T}=\begin{pmatrix}
			T_{xx}&T_{xy}\\
			T_{xy}&T_{xx}
		\end{pmatrix}.
	\end{equation}
	The co-polarized and cross-polarized transmission components are each characterized by a single scalar.
	Consequently, the incident power is split between co-polarized transmission and cross-polarized reflection under an eigen-polarized incident wave.
	\begin{figure}[h!]
		\centering\subfigure[Photo of a 3D $\mathcal{P}\cdot\mathcal{T}\cdot\mathcal{D}$ screen with bed-of-nails as AMC \cite{polarization_paper}.]{
			\includegraphics[width=.83\columnwidth]{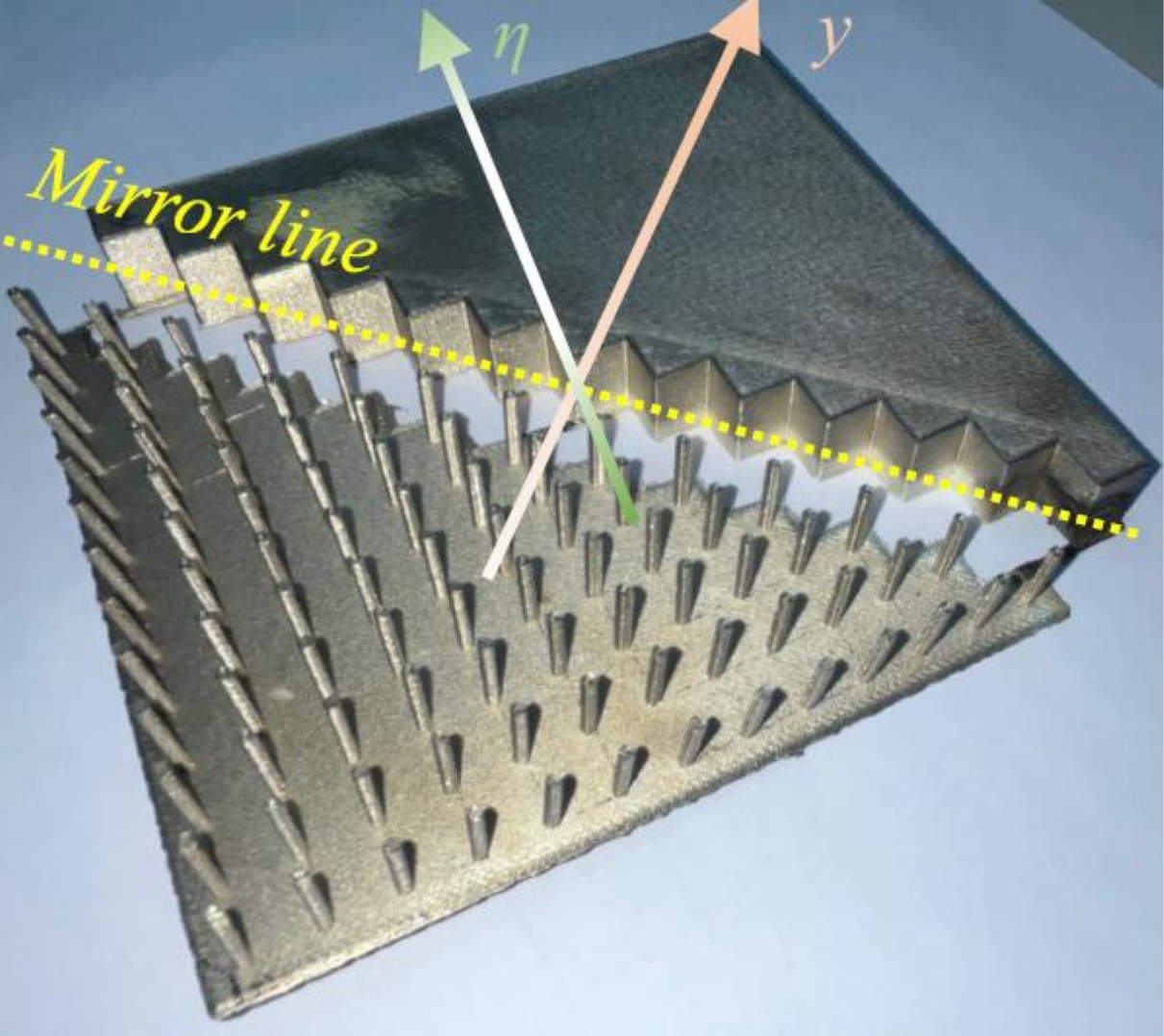}
			\label{fig:PTD_experiment_3D}}
		\centering\subfigure[Measured amplitude and phase for the two polarization States. Amplitude is the same, phase differs by $180^0$.]{
			\includegraphics[width=.98\columnwidth]{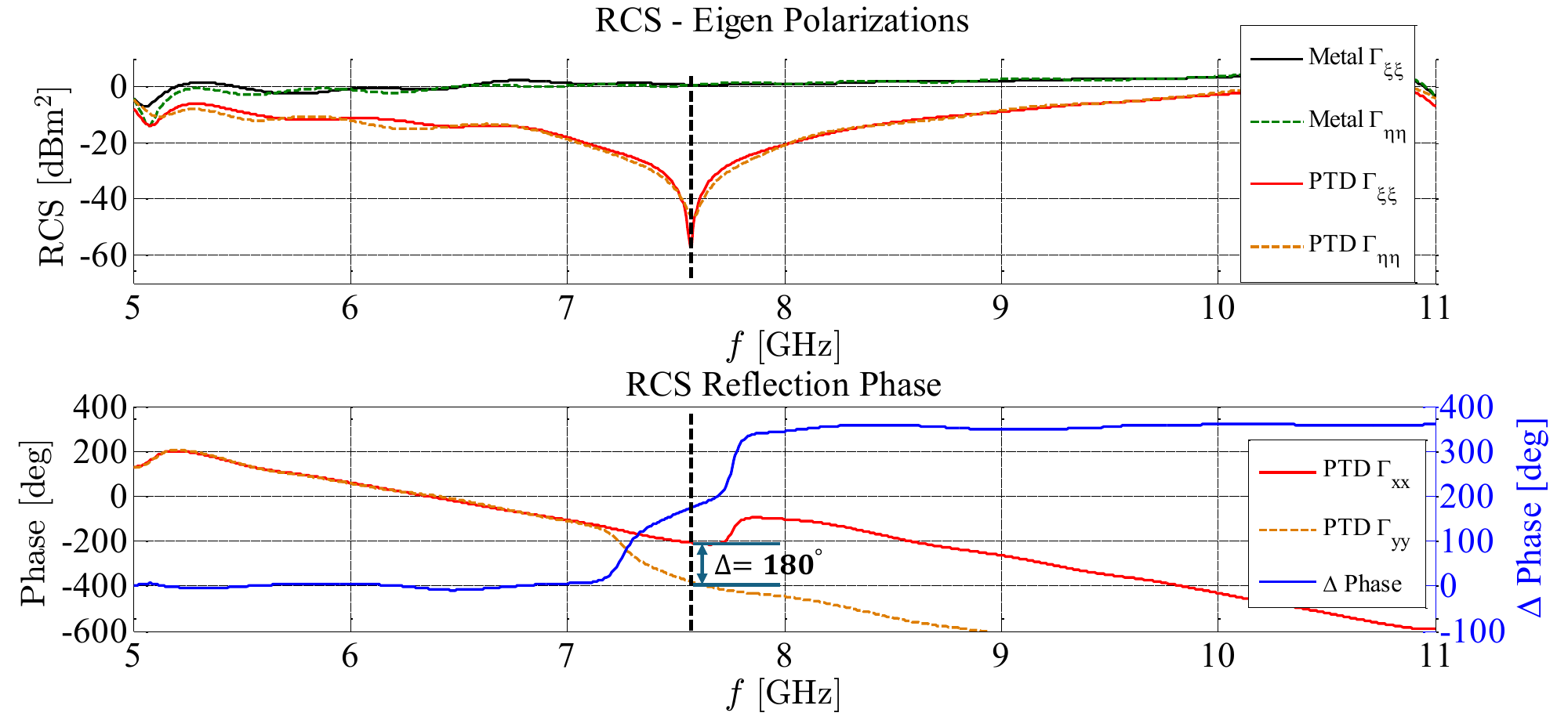}
			\label{fig:PTD_phase_dif}}
		
		\caption{\label{fig:PTD_phases}  A $\mathcal{P}\cdot\mathcal{T}\cdot\mathcal{D}$-symmetric experimental model. (a) The structure \cite{polarization_paper} is composed of PEC-like and AMC portions, comprising $\lambda/4$ pins to emulate PMC. The eigenpolarizations are denoted as $\eta$ and $\xi$ (only $\eta$ is shown in the figure). (b) Top panel - reflection coefficient of the $\mathcal{P}\cdot\mathcal{T}\cdot\mathcal{D}$ symmetric structure excited by the ''eigenpolarizations''. The results show a deep null at the AMC resonant frequency (compare to the reflection observed from a similar metallic model). Bottom panel -  reflection phase of $\hat{x}$ and $\hat{y}$ polarized waves, showing a clear $180^0$ phase difference, as expected from a $\mathcal{P}\cdot\mathcal{T}\cdot\mathcal{D}$ symmetric scatterer.}	
	\end{figure}
	
	Practical realization of  $\mathcal{P}\cdot\mathcal{T}\cdot\mathcal{D}$ symmetric surfaces, however, poses a significant design challenge. The primary limitation lies in the scarcity of natural or artificial magnetic surfaces exhibiting a sufficiently wide bandwidth. Artificial magnetic conductors (AMCs) based, e.g., on a bed-of-nails configuration, have been extensively studied \cite{Sievenpiper1999,Silveirinha2008,Polemi2011}. However, these are band-limited and may become bulky, especially in the UHF regime.
	Thick  surfaces with bed-of-nails AMCs have been realized and tested in \cite{polarization_paper}, as illustrated in Fig.~\ref{fig:PTD_experiment_3D}. The measured reflections, shown in Fig.~\ref{fig:PTD_phase_dif}, are in excellent agreement with \eqref{eq:propto}.

	In this work, we propose a design of ultrathin $\mathcal{P}\cdot\mathcal{T}\cdot\mathcal{D}$-symmetric surfaces and demonstrate a practical realization of the surface using commercially available substrates in the UHF frequency range. The design is backed by an analytical homogenization scheme (see also a semi-analytical homogenization procedure in  \cite{Geva2025Metamaterials}).
	
	In Sec.~\ref{sec:analytical_homogenization}, we introduce a configuration of the thin $\mathcal{P}\cdot\mathcal{T}\cdot\mathcal{D}$-symmetric surface. Rather than assigning separate areas for electric and magnetic materials, we use an electromagnetically balanced medium that obeys the Salisbury--Weston--Kerker (SWK) condition $\boldsymbol{\epsilon}_r=\boldsymbol{\mu}_r$ \cite{Salisbury,Weston,kerker1983}. An array of strips made of this material separated by air gaps produces a $\mathcal{P}\cdot\mathcal{T}\cdot\mathcal{D}$ symmetric surface well suited for realization in the UHF band. For narrow strips, this configuration enables a tailor-made analytical homogenization procedure presented in Sec.~\ref{sec:homogenization_procedure}, which is validated by full-wave simulations in Sec.~\ref{sec:simulations} and experimentally verified in Sec.~\ref{sec:experiment}. Finally, conclusions are drawn in Sec.~\ref{sec:conclusions}.

	\section {Analytic homogenization of an array of balanced thin strips}\label{sec:analytical_homogenization}
	
	A specific configuration is now adopted, with eyes toward possible realization. We use newly available thin electromagnetically balanced substrates that obey the SWK condition at the UHF band. A canonical problem that is amenable to a fully analytic homogenization procedure and provides an outlook for possible realization is analyzed first.  It comprises an infinite array  of thin $x$-oriented strips arranged along the $y$ axis, with inter-element spacing $d$, as seen in Fig.~\ref{fig:unit_cell}. Each rectangular strip has cross-sectional dimensions $w, h \ll \lambda$ and is characterized by relative permittivity $\epsilon_r$ and permeability $\mu_r$. Introducing air gaps between the strips plays a crucial role, as will become evident shortly.
	
	\subsection{Homogenization procedure}\label{sec:homogenization_procedure}
	The analytical homogenization approach is based on the method of averaged boundary conditions \cite[Sec.~4.2]{tretyakov_book}. 
	That serves to obtain the effective surface impedance tensor. By accounting for both the electric and magnetic responses of the thin screen, we analyze the reflection coefficients for the  $\widehat{\mathbf{x}}$ and $\widehat{\mathbf{y}}$ polarizations and demonstrate that under the SWK condition in the strips, they reproduce the characteristic anisotropic response of the $\mathcal{P}\cdot\mathcal{T}\cdot\mathcal{D}$ symmetric screen.
	We begin the homogenization process by exciting the structure with a normally incident TE, $y$-polarized plane wave. A key step in the procedure is the determination of the local fields (also: ``acting fields'') $(	E_{y}^{\mathrm{loc}},	H_{x}^{\mathrm{loc}})$ acting on the central strip. The local fields are the superposition of the contributions from all other strips plus the incident field. In this setup, each strip is represented by an axial magnetic current $\mathbf{J}_m$ and a transverse electric current $\mathbf{J}$.
	
	In \cite{Geva2026ICEAA,Geva2025Metamaterials} it was established that for the case of reciprocal  port-symmetric screen:
	\begin{equation}
		\underline{\underline{\widehat{\alpha}}}{}_{em}=-\underline{\underline{\widehat{\alpha}}}{}_{me}=0.\label{eq:opaquerm}
	\end{equation}
	This allows for the local electric and magnetic fields to be treated independently, thus enabling separate calculations of the electric and magnetic surface impedances. Additionally, since the structure is geometrically symmetric across the $yz$ plane, there is no coupling between the $\widehat{\mathbf{x}}$- and $\widehat{\mathbf{y}}$-field components, and the reflection matrix is assumed to be diagonal. 
	
	This homogenization process is valid under quasi-static conditions $k_0 w, k_0 h \ll 1$, $w, h \ll d$, and the rectangular strips can be approximated as wires with a narrow elliptical cross-section. In the past, this process was applied to electric conductors \cite{tretyakov_book}. Here, it is extended to include magneto-electrically balanced media. 
	The applicability bounds of this homogenization framework with respect to the strip dimensions and inter-element spacing are systematically evaluated in Section~\ref{sec:infinite} .
	The procedure starts with the expressions for the scattered electric and magnetic fields at the $n$-th strip as follows \cite[Sec.~5.4]{Felsen1994}, \cite[Sec.~5.6]{Harrington2001}:
	\begin{subequations}
		\begin{align}
			E_{y}^{(n)}(\rho,\phi) =& \frac{\mu_0 \, \omega \, P_{e}^{yy}}{4} \Bigg[ 
			- \jmath \, \omega \, \sin^2(\phi_n) H_0^{(2)}(k_0 \rho_n) \nonumber \\
			&- \jmath c \, \frac{\cos(2\phi_n)}{\rho_n} \, H_1^{(2)}(k_0 \rho_n) \Bigg] \nonumber \\
			&+ \frac{\omega k_0}{4} P_{m}^{xx} \sin(\phi_n) H_1^{(2)}(k_0 \rho_n),
			\\
			H_{x}^{(n)}(\rho,\phi) &= -\jmath \frac{\epsilon_0 \omega^2}{4} P_{m}^{xx} H_{0}^{(2)}(k_0 \rho_n) \nonumber \\
			&+ \frac{\omega k_0}{4} P_{e}^{yy} \sin(\phi_n) H_1^{(2)}(k_0 \rho_n).
			\label{eq:Hz_scat_dominant}
		\end{align}
	\end{subequations}
	where $H_0^{(2)}$ and $H_1^{(2)}$ are the  Hankel functions of the second kind, $\rho_n$ and $\phi_n$ denote the cylindrical coordinates from the $n$-th strip toward the central strip at the origin ($n=0$), and $P_{e}^{yy}$, $P_{m}^{xx}$ are the induced electric and magnetic dipolar moments per unit length of a representative strip. Note that the terms that are proportional to $\sin\phi_n$ vanish identically along the array axis ($\phi_n = 0, \pi$).
	
	Thus, the local field at the central strip ($n=0$) is given by 
	\begin{subequations}
		\begin{align}
			E_{y}^{\mathrm{loc}}&=E_{y}^{\mathrm{inc}}+\sum_{n \neq 0} 
			\left[ - \jmath\frac{ c \, \mu_0 \, \omega \, P_{e}^{yy}}{4} \, \frac{H_1^{(2)}(k_0 |n| d)}{|n| d} \, \right],
			\\
			H_{x}^{\mathrm{loc}} &=
			H_{x}^{\mathrm{inc}} +
			\sum_{n \neq 0}
			\left[
			-\jmath\frac{\omega^2 \epsilon_0}{4} P_{m}^{xx} H_{0}^{(2)}(k_0 |n| d)
			\right],
			\label{eq:Hz_loc_subs}
		\end{align}
	\end{subequations}
	where the exponential phase term $e^{\jmath k_{y n} n d}$ has been set to unity for our case of normal incidence. Additionally, in this infinite array case, it is assumed that all strips possess identical dipole moments.
	Using the shorthand (accounting for the factor of $2$ arising from folding the symmetric bilateral sum $\sum_{n \neq 0}$ into $2\sum_{n=1}^{\infty}$)
	\[A' = -\frac{\jmath c \, \mu_0 \, \omega}{2}, \; B' =-\jmath \frac{\omega^2 \epsilon_0}{2},\] 
	The electric and magnetic dipolar moments of the central strip can be expressed as
	\begin{subequations}
		\begin{align}
			P_{e}^{yy} 
			&= \alpha_{ee}^{yy} \, \mathbf{E}_{y}^{\mathrm{loc}}= \nonumber\\
			&= \alpha_{ee}^{yy} \left[
			\mathbf{E}_{y}^{\mathrm{inc}} 
			+ A' P_{e}^{yy} 
			\sum_{n=1}^{\infty} \frac{H_1^{(2)}(k_0 n d)}{n d}\right],	\label{eq:Pezz_self}
			\\
			P_{m}^{xx} 
			&= \alpha_{mm}^{xx} \, \mathbf{H}_{x}^{\mathrm{loc}}=\nonumber\\
			&= \alpha_{mm}^{xx} \left[
			H_{x}^{\mathrm{inc}} 
			+ B' P_{m}^{xx}
			\sum_{n=1}^{\infty} H_{0}^{(2)}(k_0 n d)
			\right].
			\label{eq:Pmzz_self}
		\end{align}
	\end{subequations}
	Here, $\alpha_{ee}^{yy}$, $\alpha_{mm}^{xx}$ denote the electric and magnetic polarizability per unit length of the isolated rectangular strip.
	The averaged surface currents are related to the average dipolar moments via 
	\begin{equation}
		\widehat{\mathbf{J}} = \jmath \, \omega \, \widehat{\mathbf{P}}_e, 	\quad\widehat{\mathbf{J}}_m = \jmath\, \omega \, \widehat{\mathbf{P}}_m,
	\end{equation}
	such that the relations between the excitation fields and the average surface currents are
	\begin{subequations}
		\begin{align}
			\mathbf{E}_y^{\mathrm{inc}}& = \frac{\widehat{\mathbf{J}} \, d}{\jmath \, \omega} 
			\left[ \frac{1 - \alpha_{ee}^{yy} A' \sum_{n=1}^{\infty} \frac{H_1^{(2)}(k_0 n d)}{n d}}{\alpha_{ee}^{yy}} \right],
			\\
			\mathbf{H}_{x}^{\mathrm{inc}} &=
			\frac{\widehat{\mathbf{J}}_m \, d}{\jmath \, \omega} 
			\left[ \frac{1 - \alpha_{mm}^{xx} B' \sum_{n=1}^{\infty} {H_0^{(2)}(k_0 n d)}}{\alpha_{mm}^{xx}} \right].
		\end{align}
	\end{subequations}
	
	In the quasi-static regime ($k_0 w, k_0 h \ll 1$), the transversal electric polarizability $\alpha_{ee}^{yy}$ of a rectangular strip of width $w$ and height $h$ cannot be written in a closed form due to field singularities at the $90^\circ$ corners. However, because the macroscopic dipole moment is governed primarily by the overall aspect ratio $h/w$ and cross-sectional area rather than localized corner singularities, the rectangular cross section can be accurately modeled by an equivalent elliptical cylinder. Accordingly, we represent the periodic rectangular strip array as a uniform array of equal-area, width-preserving elliptical cylinders with lateral width $w_{\mathrm{ell}} = w = 20\,\mathrm{mm}$ and equivalent depth $h_{\mathrm{ell}} = \frac{4}{\pi} h \approx 8.40\,\mathrm{mm}$, conserving both the cross-sectional area ($A_{\mathrm{ell}} = \frac{\pi}{4} w_{\mathrm{ell}} h_{\mathrm{ell}} = w h$) and the physical inter-strip air gap $d - w$ (a systematic comparison against alternative elliptical mappings is provided in Appendix~\ref{app:ellipse_analysis}). Incorporating the two-dimensional radiation damping condition derived from energy conservation for a lossless line dipole \cite[Sec.~4.5.2]{tretyakov_book},\cite[Eq.~(8)]{Sihvola2007}, \cite[Sec.~2.3]{Tsang2000},  the electric polarizability satisfies:
	\begin{subequations}\label{eq:polarizability_parameters}
		\begin{align}
			\mathrm{Re}\left\{\frac{1}{\alpha_{ee}^{yy}}\right\} &\approx \frac{1}{\alpha_{ee,\mathrm{static}}^{yy}} = \frac{1 + L_w(\epsilon_r - 1)}{\epsilon_0 A_{\mathrm{ell}} (\epsilon_r - 1)}, \; L_w = \frac{h_{\mathrm{ell}}}{w_{\mathrm{ell}}+h_{\mathrm{ell}}}, \\
			\mathrm{Im}\left\{\frac{1}{\alpha_{ee}^{yy}} \right\}
			&= \frac{k_0^2}{8 \epsilon_0}.
		\end{align}
	\end{subequations}
	For the longitudinal magnetic excitation ($H_x$ parallel to the strip axis), the tangential magnetic field is continuous across the cylinder boundary with zero depolarization factor, yielding an exact quasi-static magnetic polarizability independent of the cross-sectional shape \cite[Sec.~4.5.2]{tretyakov_book}, \cite{Radiative_correction}:
	\begin{subequations}\label{eq:magnetic_polarizability}
		\begin{align}
			\mathrm{Re}\left\{\frac{1}{\alpha_{mm}^{xx}}\right\} &\approx \frac{1}{\alpha_{mm,\mathrm{static}}^{xx}} = \frac{1}{\mu_0 A_{\mathrm{ell}} (\mu_r - 1)}, \\
			\mathrm{Im}\left\{\frac{1}{\alpha_{mm}^{xx}} \right\}
			&= \frac{k_0^2}{4 \mu_0}.
		\end{align}
	\end{subequations}
	where $A_{\mathrm{ell}} = \frac{\pi}{4} w_{\mathrm{ell}} h_{\mathrm{ell}} = w h$ is the cross-sectional area of the equivalent elliptical cylinder, which coincides with the rectangular strip area, ensuring that \eqref{eq:magnetic_polarizability} remains exact for the original strip while $\alpha_{ee}^{yy}$ and $\alpha_{mm}^{xx}$ are evaluated consistently from a single elliptical geometry.
	
	The total average fields near the surface are given by
	\begin{subequations}
		\begin{align}
			\widehat{\mathbf{E}}_{\mathrm{tot}} &= \mathbf{E}_{\mathrm{inc}} 
			- \frac{\eta_0}{2} \, \widehat{\mathbf{J}}= \nonumber \\
			&= \left[ \frac{d\left(1 - \alpha_{ee}^{yy} A' \sum_{n=1}^{\infty} \frac{H_1^{(2)}(k_0 n d)}{n d}\right)}{\jmath \, \omega \, \alpha_{ee}^{yy}} - \frac{\eta_0}{2} \right] \widehat{\mathbf{J}},
			\\
			\widehat{\mathbf{H}}_{\mathrm{tot}} &= \mathbf{H}_{\mathrm{inc}} 
			- \frac{1}{2\eta_0} \, \widehat{\mathbf{J}}_m=\nonumber \\
			&= \left[ \frac{d\left(1 - \alpha_{mm}^{xx} B' \sum_{n=1}^{\infty} {H_0^{(2)}(k_0 n d)}\right)}{\jmath \, \omega \, \alpha_{mm}^{xx}} - \frac{1}{2\eta_0} \right] \widehat{\mathbf{J}}_m,
		\end{align}
	\end{subequations}
	from where we can readily obtain the electric and magnetic surface impedance:
	\begin{subequations}\label{eq:Zsyymxx}
		\begin{align}
			Z_{s,yy} &= \frac{d}{\jmath \, \omega} 
			\frac{1 - \alpha_{ee}^{yy} A' \sum_{n=1}^{\infty} \frac{H_1^{(2)}(k_0 n d)}{n d}}{\alpha_{ee}^{yy}}  -\frac{\eta_0}{2} .
			\\
			Z_{m,xx} &=
			\left[\frac{d}{\jmath \, \omega } \frac{1 - \alpha_{mm}^{xx} B' \sum_{n=1}^{\infty} {H_0^{(2)}(k_0 n d)}}{\alpha_{mm}^{xx}} - \frac{1}{2\eta_0} \right]^{-1}.
		\end{align}
	\end{subequations}
	In \eqref{eq:Zsyymxx}, we have added subscripts $yy,\,xx$ to emphasize that $Z_s$ is related to electric currents along $\widehat{\mathbf{y}}$, with $Z_m$ similarly related to magnetic currents along $\widehat{\mathbf{x}}$.
	The reflection and transmission coefficients  for a thin homogenized surface can be calculated using these surface impedances via \cite{Zhu2023}:
	\begin{subequations}
		\begin{align}
			R_{yy} &= -\frac{\eta_0}{2Z_{s,yy} + \eta_0} + \frac{Z_{m,xx}}{Z_{m,xx} + 2 \eta_0}, \label{eq:ref_yy}
			\\
			T_{yy} &=
			\frac{2Z_{s,yy}}{2Z_{s,yy} + \eta_0}
			-
			\frac{Z_{m,xx}}{Z_{m,xx} + 2\eta_0},
		\end{align}
	\end{subequations}
	where the two terms in both equations  correspond to the contributions of the homogenized electric and magnetic currents, respectively.
	
	Turning now to the dual TM problem, where the fields interchange roles relative to the TE case, we have
	\begin{equation}
		E'_x = \eta_0 H_x\widehat{\mathbf{x}}, \qquad H'_y = -\frac{1}{\eta_0} E_y\widehat{\mathbf{y}}.
	\end{equation}
	We denote the TM electric and magnetic surface impedances as $Z_{s,xx}'$ and $Z_{m,yy}'$, respectively.  The reflection and transmission coefficients of the electric field of the dual problem are then obtained as
	\begin{subequations} \label{eq:reflection_coef}
		\begin{align}
			R'_{xx} &= - \frac{\eta_0}{2 Z_{s,xx}' + \eta_0} + \frac{Z_{m,yy}'}{Z_{m,yy}' + 2 \eta_0},\label{eq:reflection_coef1}
			\\ 
			T'_{xx} &=  \frac{2 Z_{s,xx}'}{2 Z_{s,xx}'+ \eta_0} - \frac{Z_{m,yy}'}{Z_{m,yy}' + 2 \eta_0}.\label{eq:trn_coef}
		\end{align} 
	\end{subequations}
	Adding the relationship between TM and TE impedances 
	\begin{equation}
		Z_{s,yy} Z_{m,yy}' = \eta_0^2, \qquad Z_{m,xx} Z_{s,xx}' = \eta_0^2,\label{eq:dual_relation}
	\end{equation}
	and substituting \eqref{eq:dual_relation} into \eqref{eq:reflection_coef},  we arrive at
	\begin{equation}
		R'_{xx} = - R_{yy}, \quad
		T'_{xx}=T_{yy}.
	\end{equation}
	Now, because the dual and original configurations are structurally identical and restrict the constitutive relationships of the strips to the SWK condition, the following applies to the TE case: 
	\begin{equation}\label{eq:identical_configuration}
		R_{yy} = - R_{xx}=-R, \quad T_{yy}=T_{xx}.
	\end{equation}
	Because the structure is geometrically symmetric across the $yz$ plane, we have $T_{yx}=T_{xy}=0$. Eq.~\eqref{eq:identical_configuration} is the hallmark of 
	$\mathcal{P}\cdot\mathcal{T}\cdot\mathcal{D}$ symmetric surfaces. Thus, the homogenized model is verified as a valid representation of such surfaces.

	One can observe that the introduction of the  air gap between the strips has enabled the structure to become $\mathcal{P}\cdot\mathcal{T}\cdot\mathcal{D}$ symmetric rather than totally nonreflective. In the limiting case, where the gap width approaches zero, the  surface as a whole  satisfies the SWK condition and would become nonreflective under normal incidence. This is reconciled with  \eqref{eq:identical_configuration} by noting that this equation is still formally valid, however with $R\to 0$.

	In summary, the complete surface impedance tensor of the strip-array surface is
	\begin{equation}
		\underline{\underline{Z}}_e =
		\begin{bmatrix}
			Z_{s,xx} & 0 \\
			0 & Z_{s,yy}
		\end{bmatrix}
		=
		\begin{bmatrix}
			\eta_0^2 / Z_{m,xx} & 0 \\
			0 & Z_{s,yy}
		\end{bmatrix},
	\end{equation}
	With the entries presented above. 
	
	\subsection{Simulations}\label{sec:simulations}
	
	\subsubsection{Infinite array}\label{sec:infinite}
	
\begin{figure}[!t]
		\centering
		\includegraphics[width=0.75\columnwidth]{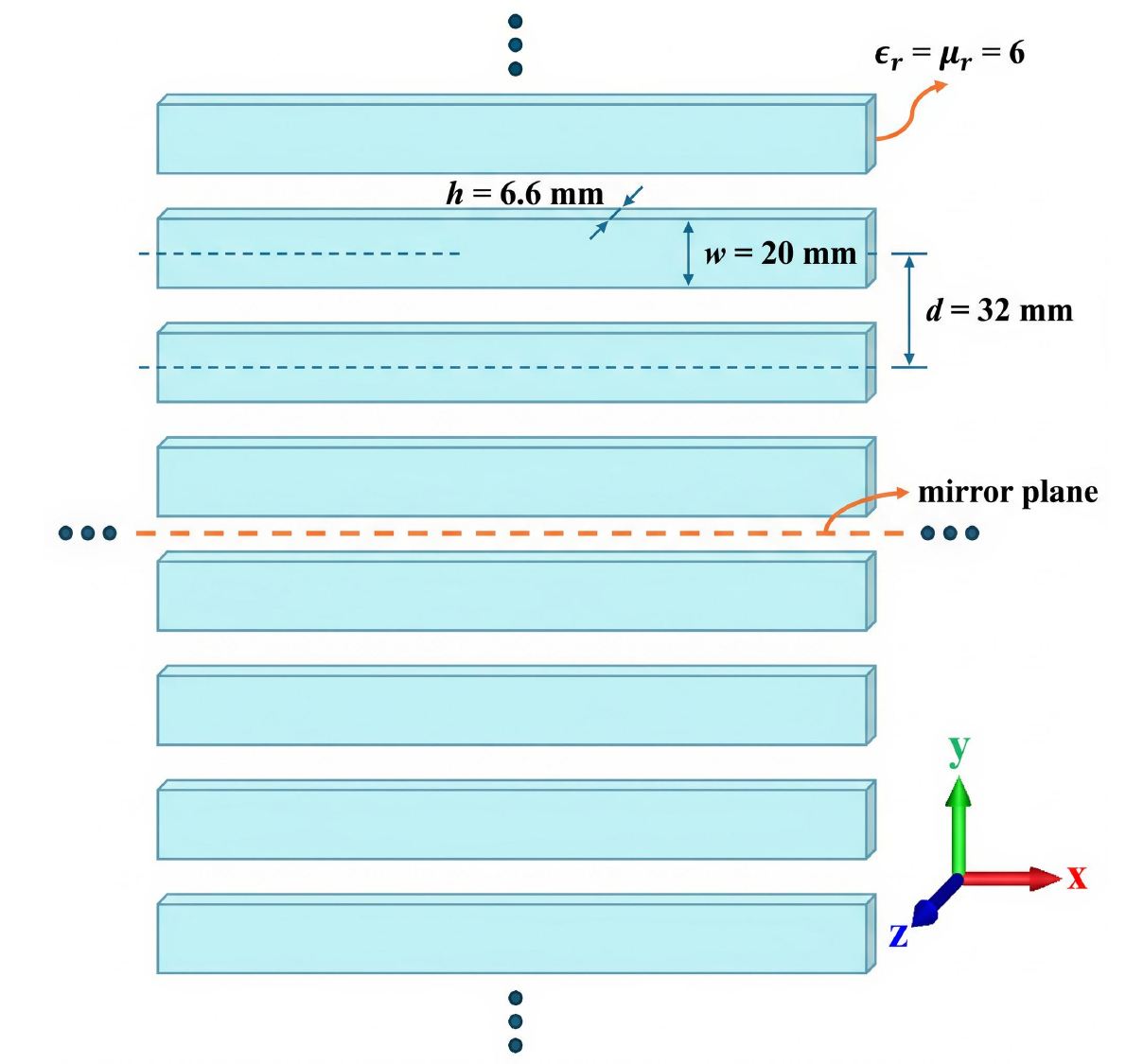}
		\caption{Three-dimensional unit-cell model of periodic magneto-dielectric strip array ($w = 20\text{ mm}$, $h = 6.6\text{ mm}$, periodicity $d$, and $\varepsilon_r = \mu_r = 6$) used in full-wave CST simulations.}
		\label{fig:unit_cell}
	\end{figure}

	To validate the analytical homogenization framework and establish its bounds of validity, the periodic configuration illustrated in Fig.~\ref{fig:unit_cell} was modeled with full-wave CST Studio Suite electromagnetic simulations  using unit-cell boundary conditions. The magneto-dielectric strips of dimensions $w = 20\text{ mm}$, $h = 6.6\text{ mm}$, characterized by $\varepsilon_r = \mu_r = 6$, are presumed to be excited by a normally incident Floquet plane wave ($\theta_{\mathrm{inc}} = 0$) polarized perpendicular to the strip axes. A parametric sweep over the array periodicity $d$ was performed, spanning filling ratios from $w/d = 0.20 \text{ to } 0.85$ across the operating range of $0.55\text{--}1.4\text{ GHz}$.

\begin{figure}[!t]
		\centering
		\includegraphics[width=\columnwidth]{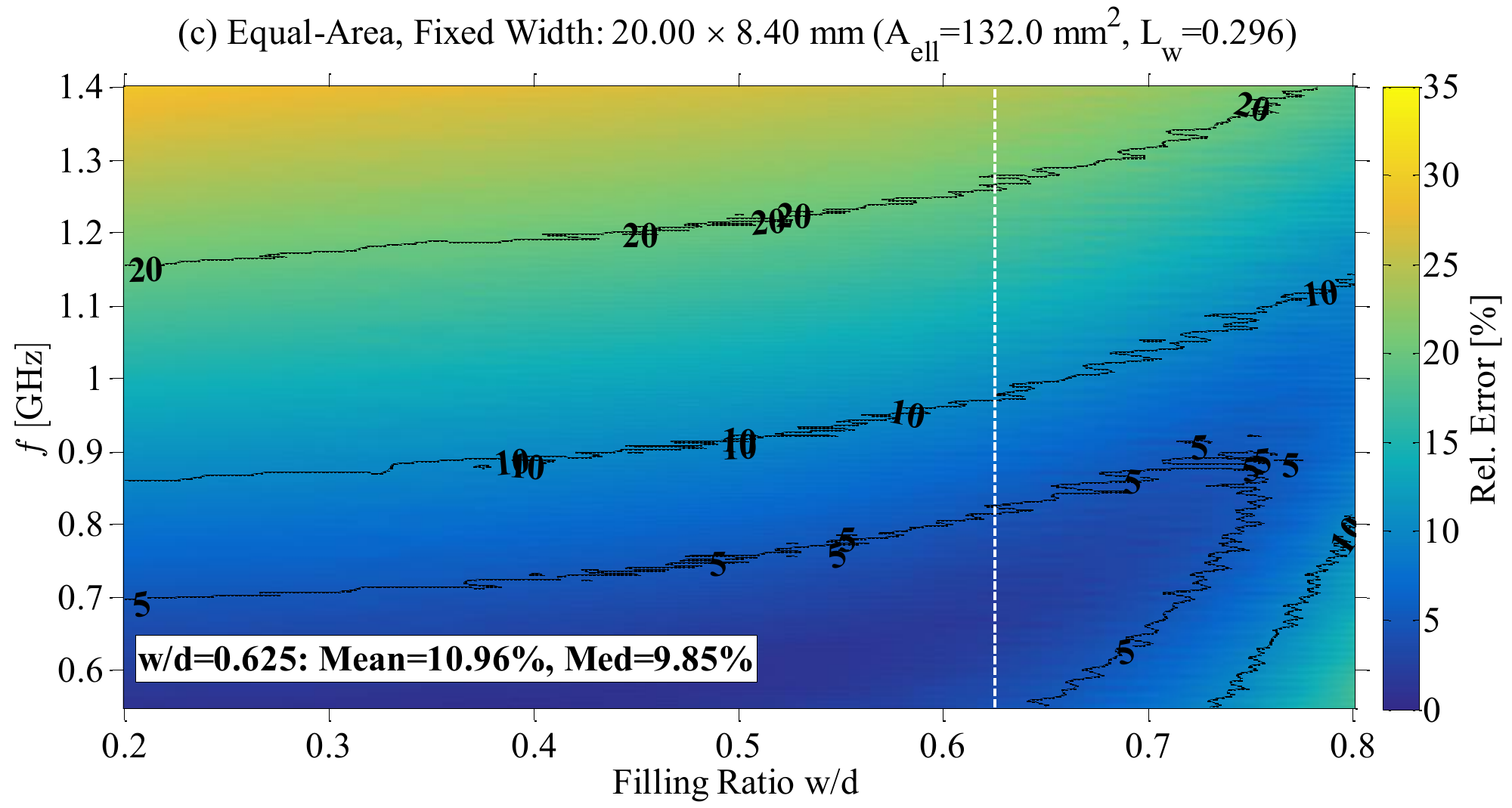}
		\caption{Two-dimensional map of the relative complex reflection error $\Delta R$ [\%] between the homogenized analytical model (equal-area, width-preserving ellipse formulation) and CST unit-cell simulations as a function of filling ratio $w/d$ and frequency. The vertical white dashed line at $w/d = 0.625$ ($d = 32\text{ mm}$) indicates the working point of the experimental prototype investigated in Sec.~\ref{sec:experiment}.}
		\label{fig:error_2d}
	\end{figure}

	To quantify the accuracy of the model over the entire two-dimensional parameter space, we define the relative complex reflection error as
	\begin{equation}\label{eq:rel_error}
		\Delta R = \frac{\left| R_{yy,\mathrm{CST}} - R_{\mathrm{yy,ana}} \right|}{\left| R_{yy,\mathrm{CST}} \right|} \times 100\%,
	\end{equation}
	which simultaneously accounts for both amplitude and phase discrepancies between the analytical reflection coefficient $R_{yy,\mathrm{ana}}$ and the full-wave CST result $R_{yy,\mathrm{CST}}$. The resulting error map over the $(w/d, f)$ space for the equal-area, width-preserving equivalent-ellipse formulation ($w_{\mathrm{ell}} = 20.00\text{ mm}$, $h_{\mathrm{ell}} = 8.40\text{ mm}$) is presented in Fig.~\ref{fig:error_2d}, overlaid with constant-error contours. In the low-to-mid frequency regime and for moderate filling ratios, the analytical model exhibits high accuracy, maintaining relative errors below $5\text{--}10\%$. As expected, the discrepancy increases gradually toward the upper frequency limit and at high filling ratios ($w/d \to 0.80$), where internal field retardation within the high-index strip cross section ($w \approx 0.56\lambda_{\mathrm{mat}}$ at $1.4\text{ GHz}$) and inter-strip proximity produce stronger near-field higher-order multipole interactions beyond the quasi-static dipole approximation. Conversely, at the lowest frequencies and sparse filling ratios, minor absolute deviations stemming from the rectangular-to-elliptical cross-section approximation and numerical mesh discretization are slightly amplified in \eqref{eq:rel_error} due to the inherently small magnitude of $|R_{yy,\mathrm{CST}}|$.
	
	The vertical white dashed line in Fig.~\ref{fig:error_2d} marks the filling ratio $w/d = 0.625$ ($d = 32\text{ mm}$), which corresponds to the design point of the fabricated prototype experimentally characterized in Sec.~\ref{sec:experiment} below. As indicated by the contour lines, this operating point lies well within the low-error validity region of the homogenized model across the majority of the operating frequency range, achieving a mean relative error of $10.96\%$ and a sub-$10\%$ median error of $9.85\%$ across the $0.55\text{--}1.40\text{ GHz}$ range (compared to a global map mean of $12.18\%$ and median of $11.33\%$), establishing a reliable analytical basis for the finite-array scattering analysis and experimental comparison that follow. A systematic sensitivity comparison against alternative equivalent-ellipse parameterizations is provided in Appendix~\ref{app:ellipse_analysis}.
	
\begin{figure}[!t]
		\centering
		\includegraphics[width=\columnwidth]{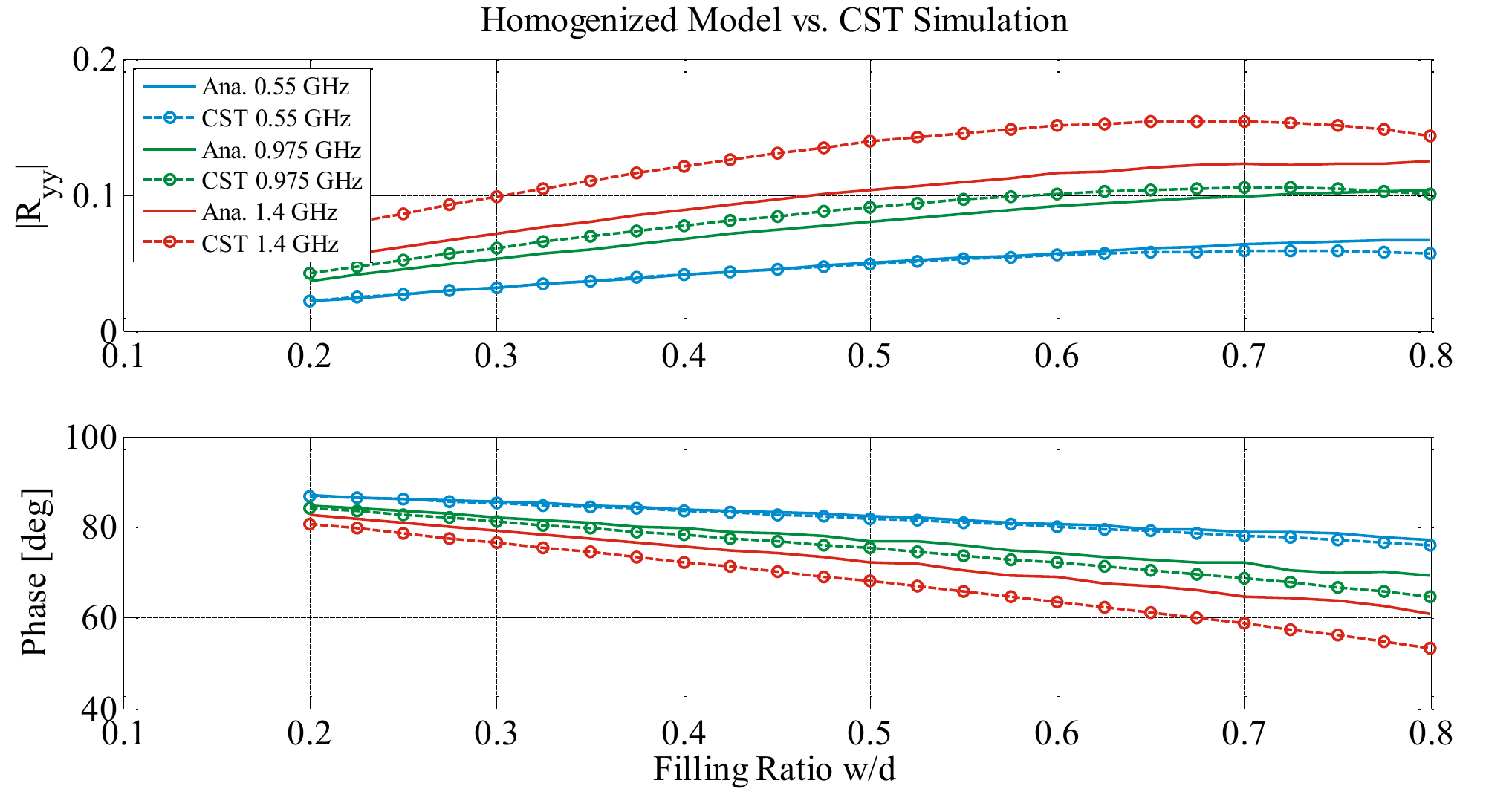}
		\caption{One-dimensional cross sections comparing the analytical homogenization model and full-wave CST simulations for the magnitude (top) and phase (bottom) of the reflection coefficient $R_{yy}$ as a function of the filling ratio $w/d$ at $0.55$, $0.975$, and $1.4\text{ GHz}$.}
		\label{fig:error_1d}
	\end{figure}

	To illustrate how this global agreement is manifested in both amplitude and phase, Fig.~\ref{fig:error_1d} presents one-dimensional horizontal cross-sections of the parameter space at three representative frequencies: the lower range edge ($0.55\text{ GHz}$), center frequency ($0.975\text{ GHz}$), and upper edge ($1.4\text{ GHz}$). Close agreement between the analytical model and full-wave simulations is observed in both $|R_{yy}|$ and the unwrapped reflection phase across filling ratios, confirming that the effective polarizability formulation, incorporating the equal-area, width-preserving elliptical cylinder approximation and periodic lattice interaction sums, captures the scattering response of the finite-thickness strips quite accurately. 
	
\begin{figure}[!t]
		\centering
		\includegraphics[width=\columnwidth]{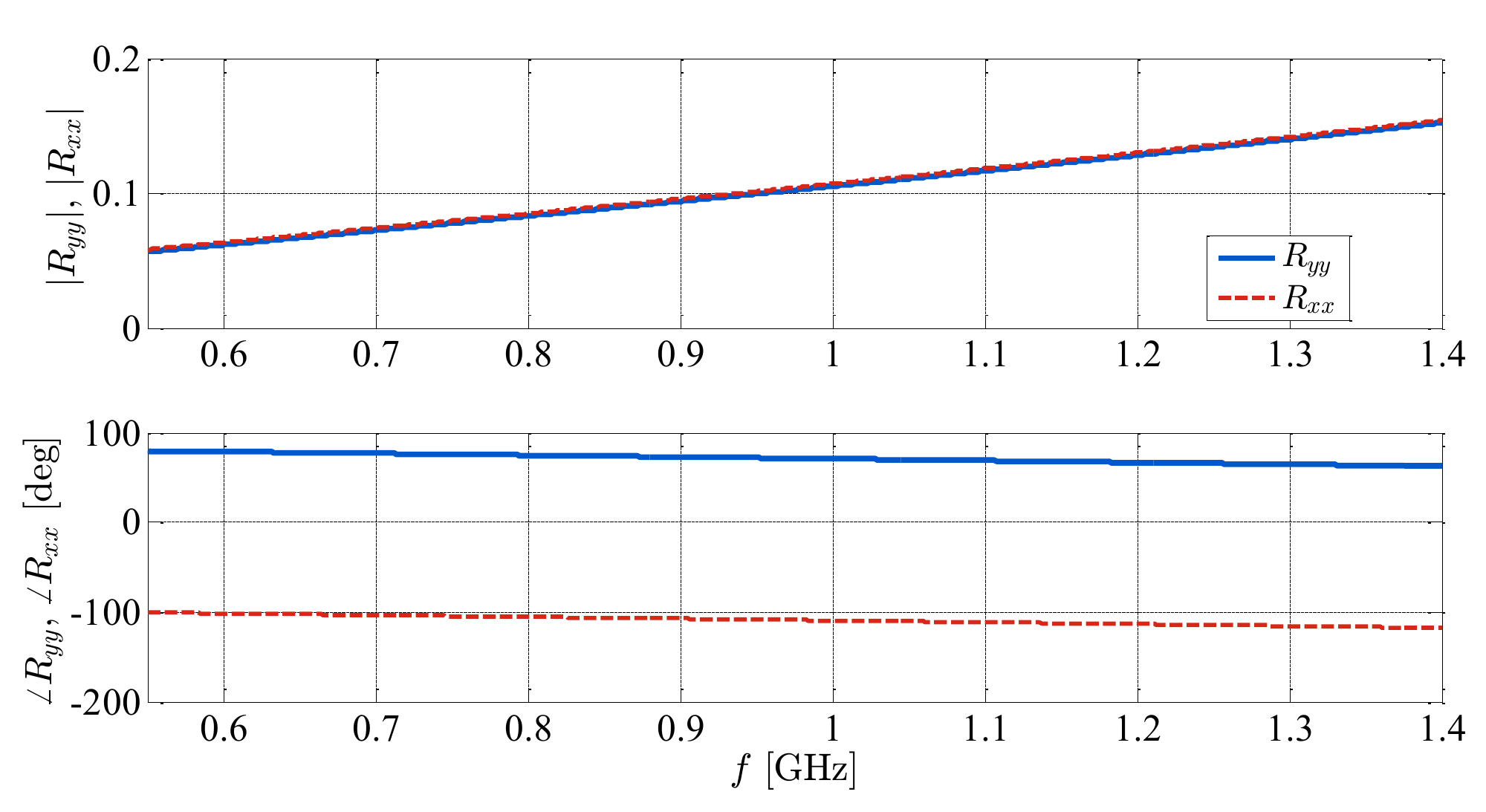}
		\caption{Magnitude (top) and phase (bottom) of the co-polarized reflection coefficients $R_{yy}$ and $R_{xx}$ at the experimental working point $d = 32\text{ mm}$ ($w/d = 0.625$).}
		\label{fig:reflection_32mm}
	\end{figure}

\begin{figure}[!t]
		\centering
		\includegraphics[width=\columnwidth]{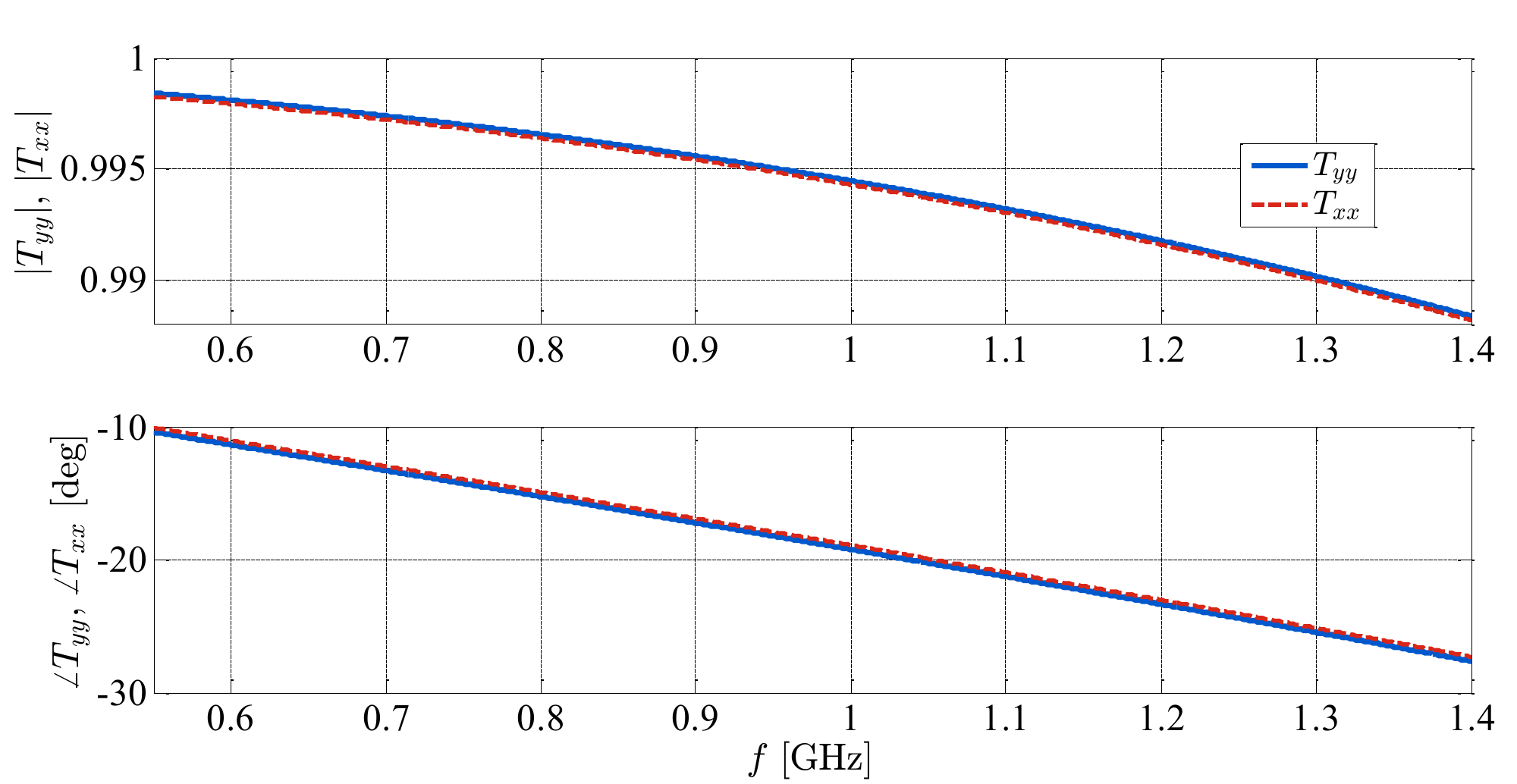}
		\caption{Magnitude (top) and phase (bottom) of the co-polarized transmission coefficients $T_{yy}$ and $T_{xx}$ at the experimental working point $d = 32\text{ mm}$ ($w/d = 0.625$).}
		\label{fig:transmission_32mm}
	\end{figure}

	To examine the polarization-dependent scattering behavior at the experimental operating point, the periodicity is fixed at $d = 32\text{ mm}$  ($w/d$ = 0.625), marked by the vertical white dashed line in Fig.~\ref{fig:error_2d} and used in the experiment in Sec.~\ref{sec:experiment}. Figs.~\ref{fig:reflection_32mm} and~\ref{fig:transmission_32mm} present the magnitudes and phases of the co-polarized reflection ($R_{yy}$, $R_{xx}$) and transmission ($T_{yy}$, $T_{xx}$) coefficients across the $0.55\text{--}1.4\text{ GHz}$ range for both orthogonal linear polarizations under normal incidence.
	
	As shown in Fig.~\ref{fig:reflection_32mm}, the reflection magnitudes $|R_{yy}|$ and $|R_{xx}|$ are virtually identical throughout the entire frequency range, showing a linear increase with frequency. This behavior reflects the subwavelength quasi-static regime in which the effective electric and magnetic sheet susceptibilities scale proportionally with $\omega$. In the bottom panel of Fig.~\ref{fig:reflection_32mm}, both reflection phases $\angle R_{yy}$ and $\angle R_{xx}$ decrease linearly with frequency while maintaining a constant $180^\circ$ phase difference across the range. Together, these results confirm the anti-symmetric reflection relation $R_{xx} = -R_{yy}$, which is a hallmark of  $\mathcal{P}\cdot\mathcal{T}\cdot\mathcal{D}$-symmetric magneto-dielectric surfaces.
	
	The corresponding transmission characteristics are shown in Fig.~\ref{fig:transmission_32mm}. Both $|T_{yy}|$ and $|T_{xx}|$ are practically indistinguishable across the operating range, and the transmission phases $\angle T_{yy}$ and $\angle T_{xx}$ likewise coincide with a smooth linear decrease as a function of frequency. Because the cross-polarized transmission vanishes by structural symmetry ($T_{xy} = T_{yx} = 0$) while the co-polarized components are equal in both amplitude and phase ($T_{xx} = T_{yy}$), the transmission response is bi-symmetric as theoretically predicted and, more specifically, completely isotropic (polarization-independent) across the range.
	
	Simulated cross-polarized reflection and transmission components are essentially nil ($<-100~\mathrm{dB}$) and are omitted here for brevity.

	Furthermore, the transmission phase associated with each polarization differs by \(90^\circ\) from the corresponding reflection-phase component, in agreement with the behavior predicted for a lossless scatterer satisfying the conditions of isotropic transmission.  This again substantiates the performance of the  structure as an equivalent $\mathcal{P}\cdot\mathcal{T}\cdot\mathcal{D}$ scatterer. 
	\subsubsection{Finite structure: radar cross-sectional simulations}\label{sec:rcs}
	
\begin{figure}[!t]
		\centering
		\includegraphics[width=0.70\columnwidth]{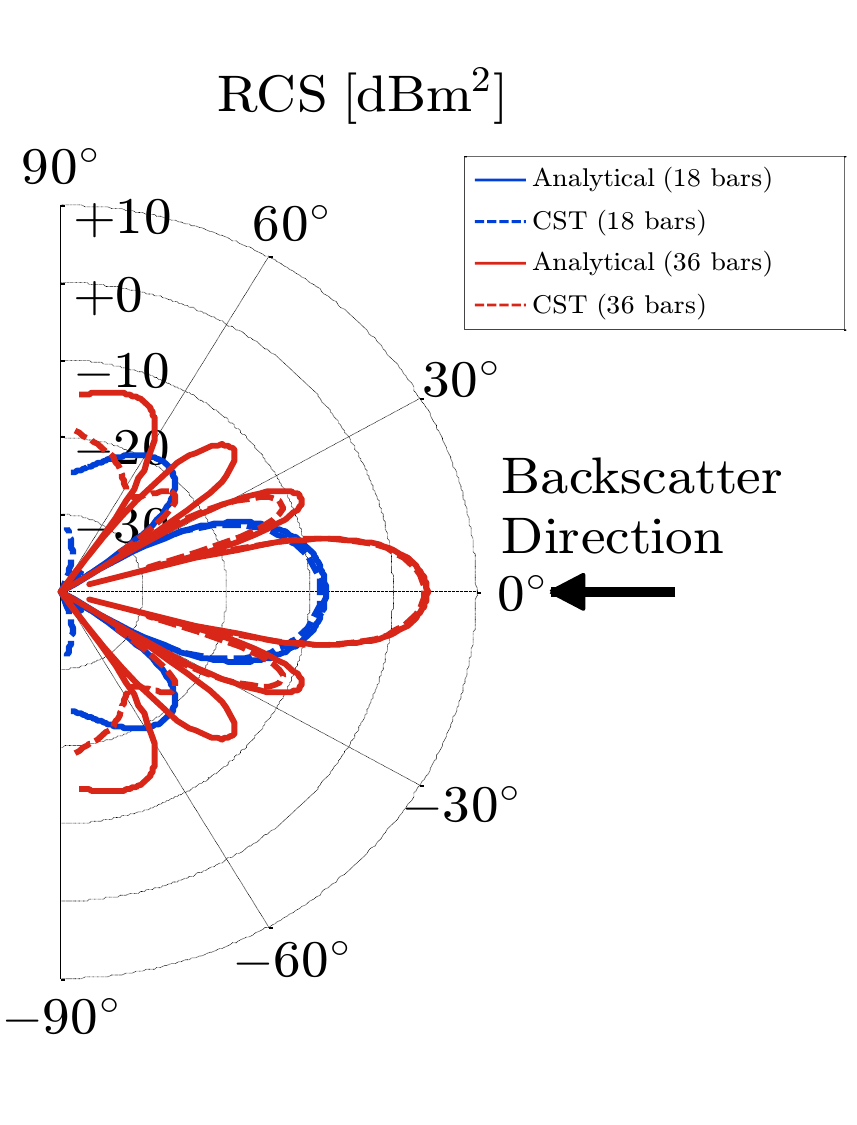}
		\caption{Comparison between the analytical homogenized model (solid lines) and full-wave CST simulations (dashed lines) of the backscatter RCS pattern at the center frequency ($f = 0.975\text{ GHz}$) for two finite square arrays with strip thickness $h = 6.6\text{ mm}$: 18 strips ($564\text{ mm} \times 564\text{ mm}$, blue) and 36 strips ($1140\text{ mm} \times 1140\text{ mm}$, red).}
		\label{fig:rcs_18vs36}
	\end{figure}

	To test the applicability of the analytical homogenization formulation to practical finite-sized apertures, the bistatic backscatter RCS was evaluated at the center frequency of $f = 0.975\text{ GHz}$ for two finite square arrays composed of magneto-dielectric strips with periodicity $d = 32\text{ mm}$, width $w = 20\text{ mm}$, and thickness $h = 6.6\text{ mm}$: a smaller 18-strip panel ($564\text{ mm} \times 564\text{ mm}$), which closely approximates the experimental configuration of Sec.~\ref{sec:experiment}, and a larger 36-strip panel ($1140\text{ mm} \times 1140\text{ mm}$) that more closely approaches the infinite-array limit. Fig.~\ref{fig:rcs_18vs36} compares the resulting analytical RCS patterns against simulations across the rear half-space.
	
	In both configurations, excellent agreement between simulations and analytical results is achieved in the backscatter direction ($\theta = 0^\circ$) and throughout the main lobe around the specular reflection. Also, doubling the linear dimensions from 18 to 36 strips increases the peak specular RCS by approximately $12\text{ dB}$ (consistent with the quadratic scaling with aperture area, while halving the main-lobe beamwidth behavior that is captured accurately by both methods. As the observation angle moves away from the main lobe into the sidelobe region, a progressive discrepancy emerges, with the analytical model tending to overestimate the scattered levels toward grazing angles. This deviation is expected because the analytical formulation assumes uniform infinite-array currents abruptly truncated at the panel boundaries and neglects edge diffraction, boundary current tapering, and finite-thickness effects at oblique angles. Consistent with this interpretation, the discrepancy is noticeably more pronounced for the smaller 18-strip structure, where edge effects occupy a larger fraction of the aperture, whereas for the larger 36-strip panel, the agreement extends clearly into the first nulls and first sidelobes region, demonstrating rapid convergence toward the infinite-array homogenization limit as the electrical size increases.
	
	\subsubsection{Finite Structure - Circular Polarization Incidence}\label{sec:cp_incidence}
	
\begin{figure}[!t]
		\centering
		\includegraphics[width=0.7\columnwidth]{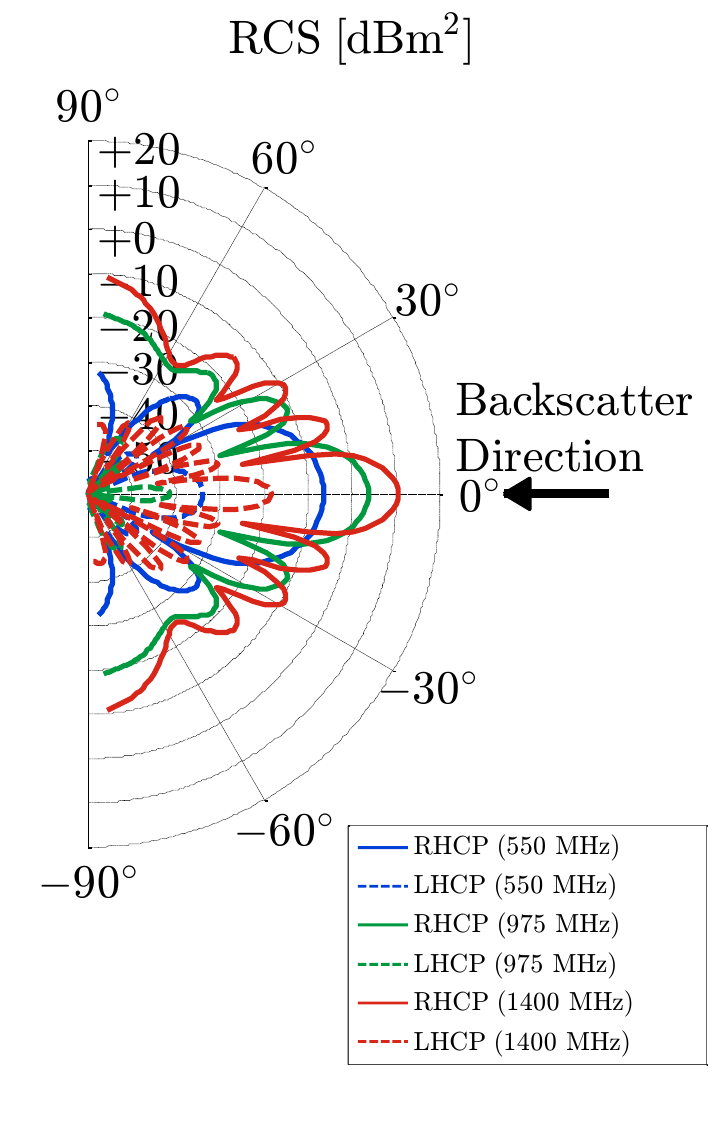}
		\caption{Full-wave CST backscatter RCS patterns of the finite 36-strip array ($1140\text{ mm} \times 1140\text{ mm}$) under normally incident RHCP illumination at $550\text{ MHz}$ (blue), $975\text{ MHz}$ (green), and $1400\text{ MHz}$ (red). Solid and dashed curves denote the reflected RHCP (co-polarized) and LHCP (cross-polarized) components, respectively.}
		\label{fig:rcs_cp}
	\end{figure}

	To further examine the polarization-preserving properties of the proposed structure under circularly polarized excitation, the finite 36-strip array was  illuminated at normal incidence by a right-hand circularly polarized (RHCP) plane wave. Fig.~\ref{fig:rcs_cp} presents the resulting full-wave CST backscatter RCS patterns for both the co-polarized (RHCP, solid lines) and cross-polarized (LHCP, dashed lines) reflected components at $550$, $975$, and $1400\text{ MHz}$.
	
	Across the entire operating range, the co-polarized backscatter response strongly dominates the cross-polarized component in the main lobe and along the backscatter direction ($\theta = 0^\circ$). Specifically, at $\theta = 0^\circ$, the co-to-cross polarization isolation reaches approximately $25\text{ dB}$ at $550\text{ MHz}$, exceeds $40\text{ dB}$ at the center frequency of $975\text{ MHz}$, and remains above $30\text{ dB}$ at $1400\text{ MHz}$, while the peak RHCP RCS scales upward with frequency as the electrical aperture size increases. This handedness-preserving behavior is the direct physical signature of the $\mathcal{P}\cdot\mathcal{T}\cdot\mathcal{D}$ symmetric scatterer with $R_{xx} = -R_{yy}$.
	
	Linear polarization inversion was also examined by exciting the structure with a plane wave polarized $\phi^{+}=45^{\circ}$ relative to the $x$ axis, corresponding to the eigenpolarization basis. Here, the cross-polarized component at $\phi^{-}=-45^{\circ}$ exceeds the co-polarized response, with cross-to-co-polarization ratios of $27.6~\mathrm{dB}, 40.1~\mathrm{dB}\text{ and } 29.4~\mathrm{dB}$ for the frequencies $550, 975\text{ and } 1400\text{ MHz}$, respectively. These results confirm the high efficiency of the polarization-conversion mechanism.
	Collectively, these findings demonstrate that the proposed structure operates as an ultrathin, broadband $\mathcal{P}\!\cdot\!\mathcal{T}\!\cdot\!\mathcal{D}$ scatterer, providing strong polarization control with thicknesses substantially below those required in conventional $\lambda/4$ implementations.

	\section{Experimental Validation}\label{sec:experiment}
	\subsection{Prototype Design and Simulations}\label{sec:sim_prototype}
\begin{figure}[!t]
		\centering
		\includegraphics[width=0.9\columnwidth]{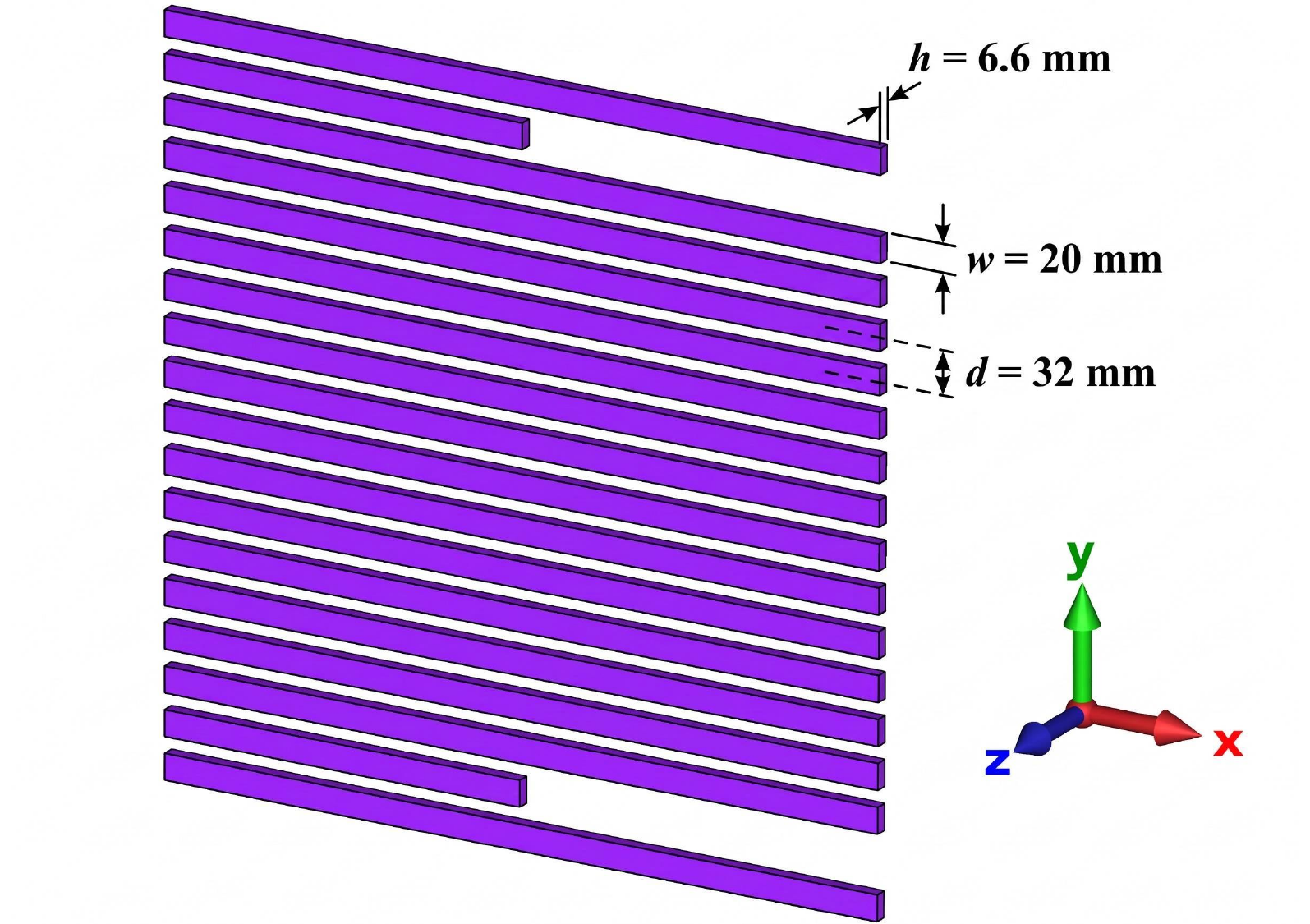}
		\caption{Finite $\mathcal{P}\cdot\mathcal{T}\cdot\mathcal{D}$-symmetric scatterer made of MAGTREX~555 laminate ($w = 20\,\text{mm}$, $d = 32\,\text{mm}$, $h = 6.6\,\text{mm}$, footprint $564 \times 563\,\text{mm}^2$). The 18-strip array with half of each penultimate strip removed eliminates the additional geometric symmetry about the $yz$ plane.}
		\label{fig:magtrex_structure}
	\end{figure}

	To realize a practical prototype with commercially available media, we designed the finite 18-strip planar array in Fig.~\ref{fig:magtrex_structure} using Rogers MAGTREX~555 magneto-dielectric laminate~\cite{magtrex555}. Each strip has width $w = 20\,\text{mm}$, center-to-center pitch $d = 32\,\text{mm}$, and thickness $h = 6.6\,\text{mm}$ (standard $0.260\text{-in}$ laminate), yielding an overall aperture $564 \times 563\,\text{mm}^2$ that balances material use against a measurable scattering cross-section. To ensure that the structure is strictly $\mathcal{P}\cdot\mathcal{T}\cdot\mathcal{D}$, we removed  half of each of the two penultimate strips (adjacent to the outermost strips) such that the mirror  is the only symmetry plane. In this sense, the analysis in Sec.~\ref{sec:analytical_homogenization}
	now serves as a good approximation for the structure. Also, actual parameters of the medium are needed.
	To this end, simulations were performed across the $550\text{--}1400\,\text{MHz}$ range ($87.2\%$ bandwidth). As indicated in the data sheet \cite{magtrex555}, the laminate exhibits a nonideal electric--magnetic balance: in the lower frequency range up to $500\,\text{MHz}$ (and at the specific $400\,\text{MHz}$ data sheet specification point), the nominal in-plane permittivity and permeability are already slightly mismatched at approximately $\varepsilon_r \approx 6.5$ and $\mu_r \approx 6.0$ with low dielectric loss, whereas at higher frequencies, the permeability rolls off and magnetic losses increase.
	
\begin{figure*}[!t]
		\centering
		\includegraphics[width=\textwidth]{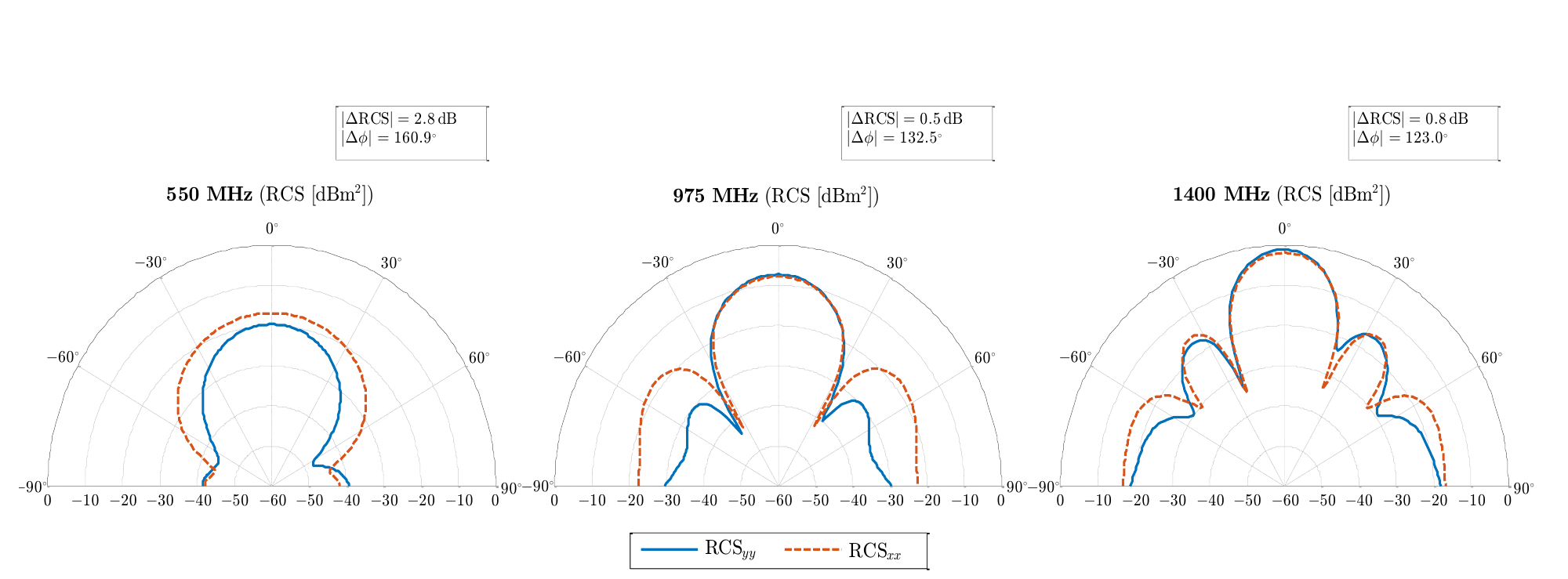}
		\caption{Simulated co-polarized monostatic backscattering patterns ($\mathrm{RCS}_{yy}$, solid blue; $\mathrm{RCS}_{xx}$, dashed orange) of the symmetry-broken 18-strip MAGTREX~555 array in the backward hemisphere ($\theta \in [-90^\circ, 90^\circ]$) at $550\,\text{MHz}$, $975\,\text{MHz}$, and $1400\,\text{MHz}$ (radial scale $-60$ to $0\,\text{dBm}^2$, $10\,\text{dB}$ steps). Insets report broadside ($\theta = 0^\circ$) differences: $|\Delta\mathrm{RCS}| = 2.8\,\text{dB}$, $|\Delta\phi| = 160.9^\circ$ ($550\,\text{MHz}$); $|\Delta\mathrm{RCS}| = 0.5\,\text{dB}$, $|\Delta\phi| = 132.5^\circ$ ($975\,\text{MHz}$); and $|\Delta\mathrm{RCS}| = 0.8\,\text{dB}$, $|\Delta\phi| = 123.0^\circ$ ($1400\,\text{MHz}$).}
		\label{fig:rcs_experiment}
	\end{figure*}

	Figure~\ref{fig:rcs_experiment} shows the simulated co-polarized backscattering patterns ($\mathrm{RCS}_{yy}$ and $\mathrm{RCS}_{xx}$) at the range edges ($550$ and $1400\,\text{MHz}$) and center frequency ($975\,\text{MHz}$). Despite substrate dispersion and imbalance, the array closely approximates a wideband $\mathcal{P}\cdot\mathcal{T}\cdot\mathcal{D}$ response while remaining electrically thin ($0.012\lambda_0$ at $550\,\text{MHz}$ to $0.031\lambda_0$ at $1400\,\text{MHz}$). At broadside ($\theta = 0^\circ$), the amplitude imbalance is $|\Delta\mathrm{RCS}| = 2.8\,\text{dB}$ at $550\,\text{MHz}$, improving to $0.5\,\text{dB}$ at $975\,\text{MHz}$ and $0.8\,\text{dB}$ at $1400\,\text{MHz}$, with close agreement across the main lobe. Simultaneously, $|\Delta\phi|$ shifts from $160.9^\circ$ ($550\,\text{MHz}$) to $132.5^\circ$ ($975\,\text{MHz}$) and $123.0^\circ$ ($1400\,\text{MHz}$), reflecting the high-frequency $\mu_r$ roll-off and magnetic loss. Simulating an identical geometry with an ideal, lossless, dispersion-free medium ($\varepsilon_r = \mu_r = 6$) yields $|\Delta\mathrm{RCS}| \le 0.8\,\text{dB}$ and a phase deviation of only a few tenths of a degree from $180^\circ$, confirming that all residual deviations originate solely from substrate nonidealities rather than from finite-array edge diffraction.
	
	\subsection{Prototype Fabrication and Measurement Setup}
	
\begin{figure}[htbp]
		\centering
		\begin{minipage}[b]{0.499\columnwidth}
			\centering
			\includegraphics[width=\linewidth]{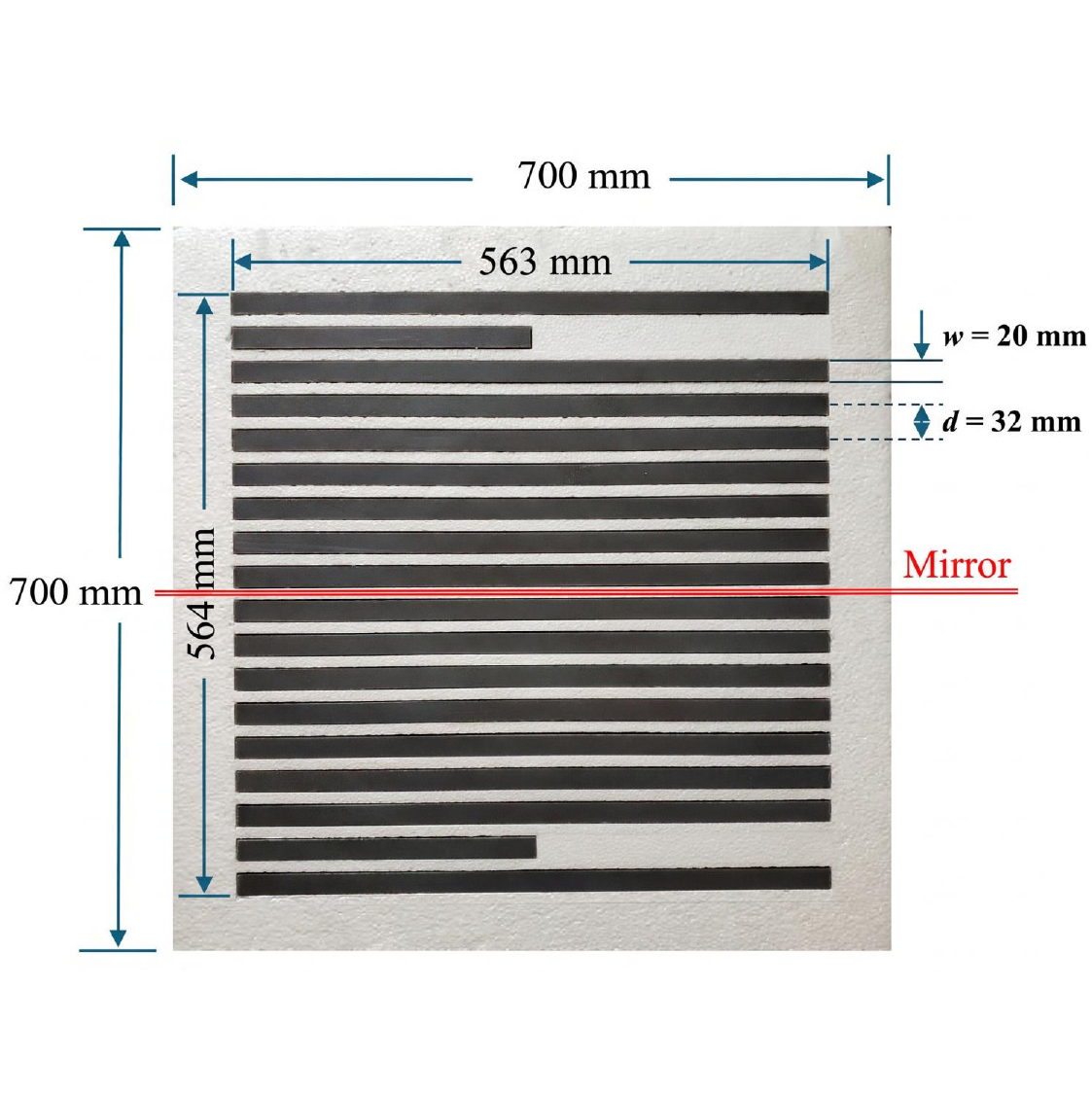}\\[2pt]
			{\footnotesize (a)}
		\end{minipage}\hfill
		\begin{minipage}[b]{0.499\columnwidth}
			\centering
			\includegraphics[width=\linewidth]{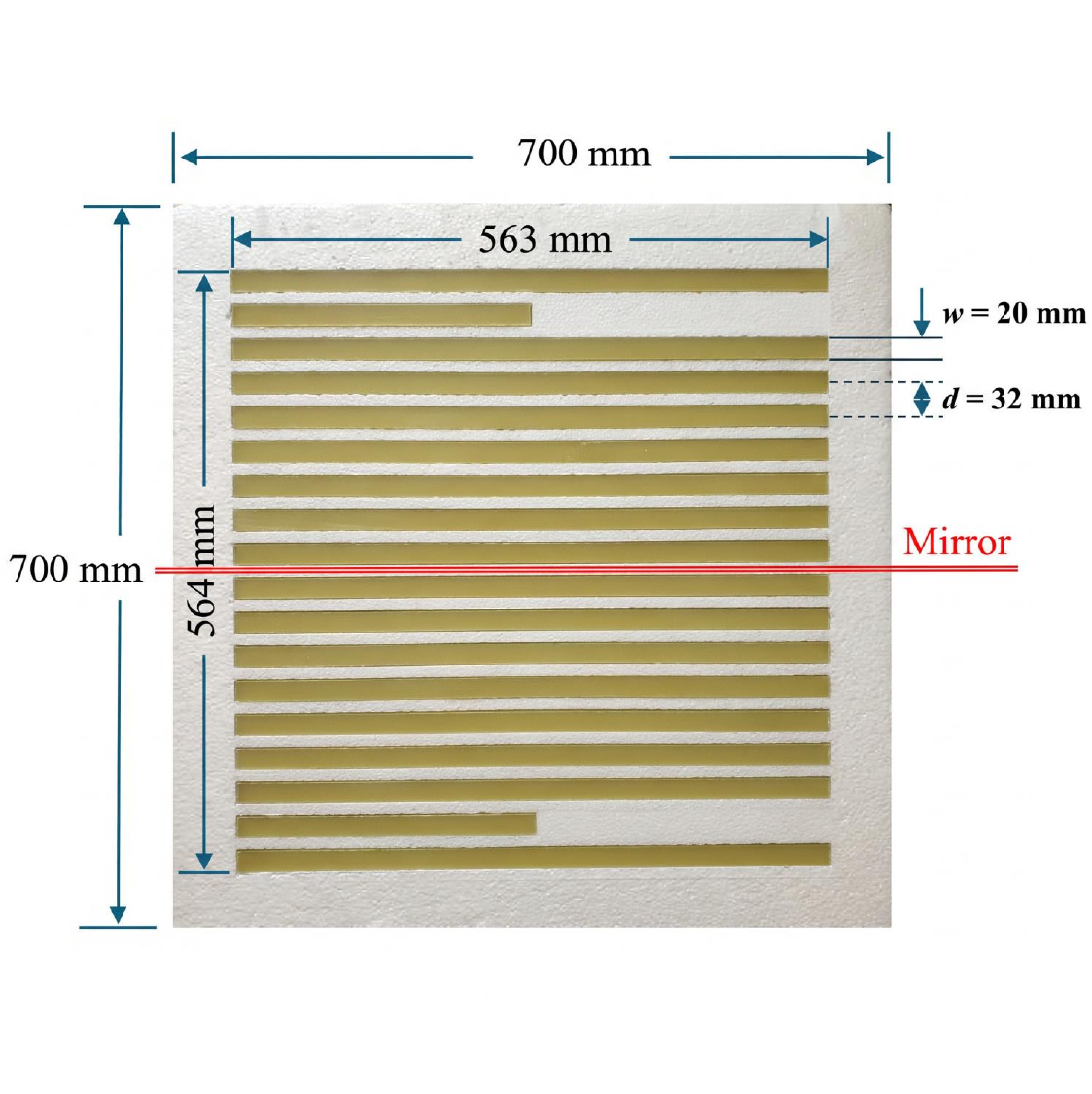}\\[2pt]
			{\footnotesize (b)}
		\end{minipage}
		\caption{Fabricated $564 \times 563\,\text{mm}^2$ 18-strip arrays ($w = 20\,\text{mm}$, $d = 32\,\text{mm}$, $h = 6.6\,\text{mm}$): (a) MAGTREX~555 $\mathcal{P}\cdot\mathcal{T}\cdot\mathcal{D}$ prototype and (b) FR4 reference structure. Both are embedded in a $700 \times 700\,\text{mm}^2$ strict foam.}
		\label{fig:configurations}
	\end{figure}

	The 18-strip MAGTREX~555 prototype designed in Section~\ref{sec:sim_prototype} was fabricated alongside an identically dimensioned conventional FR4 array serving as a nonsymmetric dielectric reference (Fig.~\ref{fig:configurations}). Free-space characterization was conducted in an anechoic chamber using a vector network analyzer (VNA) and LP-400 log-periodic antennas, spanning both the nominal homogenized regime and the dispersive UHF band.

\begin{figure}[htbp]
		\centering
		\includegraphics[width=1\columnwidth]{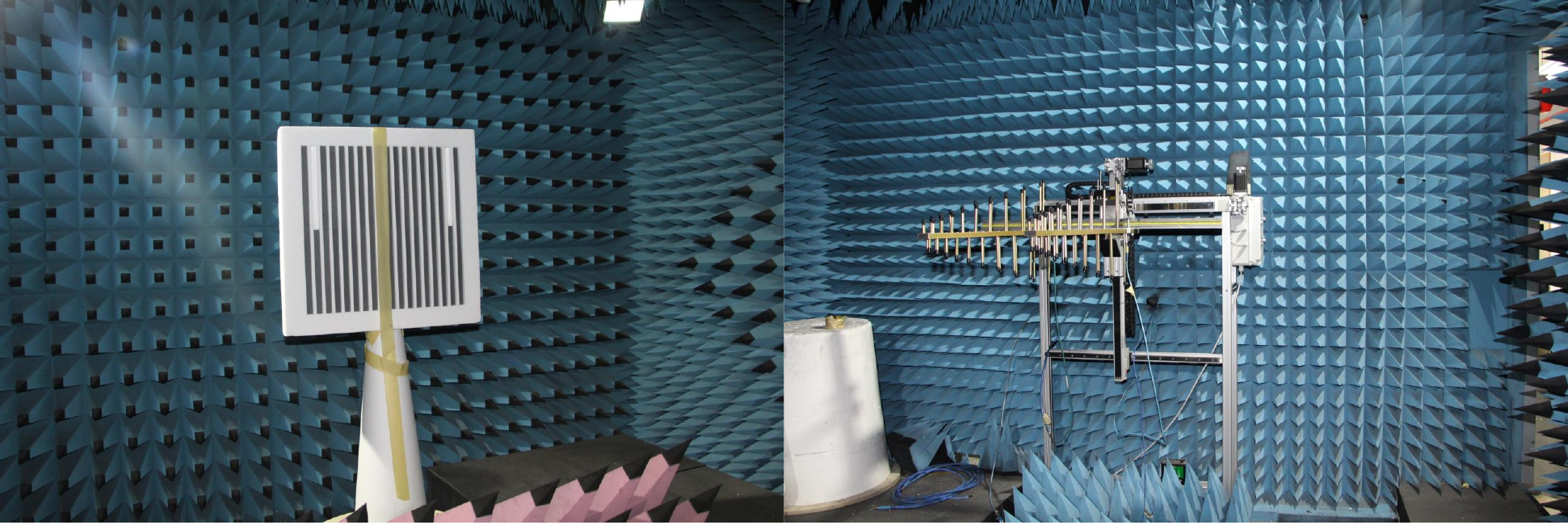}
		\caption{Anechoic chamber monostatic backscatter RCS measurement setup with co-located Tx/Rx LP-400 antennas at a $4\,\text{m}$ standoff distance.}
		\label{fig:rcs_setup}
	\end{figure}

\begin{figure}[htbp]
		\centering
		\includegraphics[width=1\columnwidth]{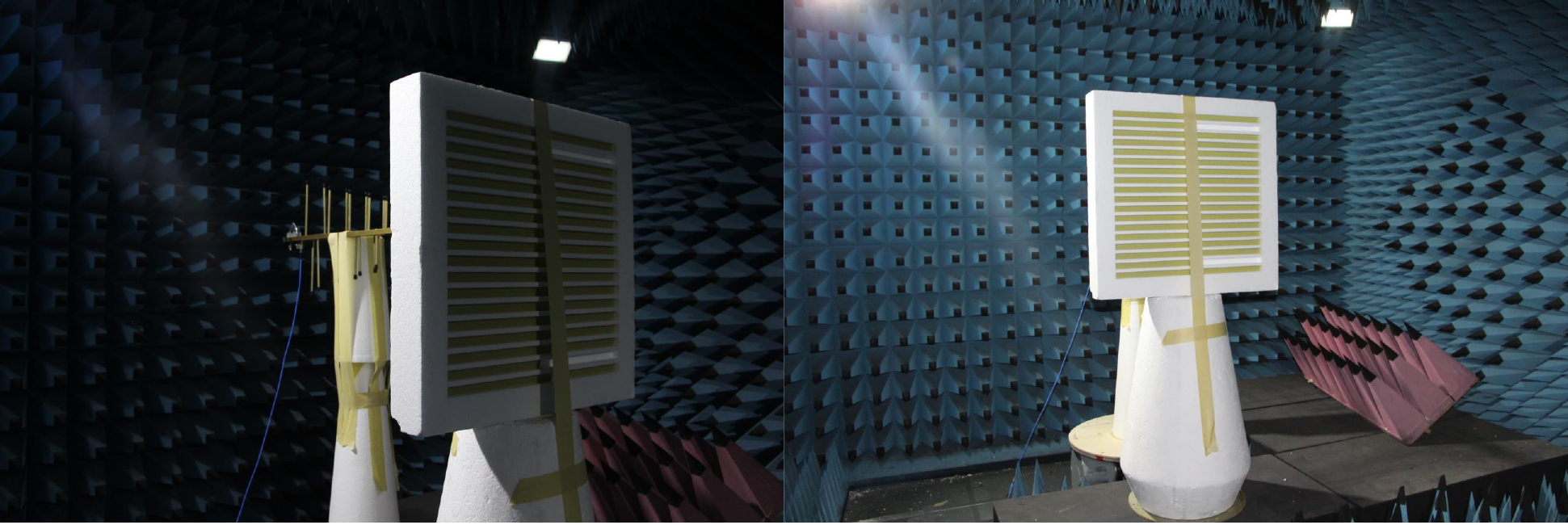}
		\caption{Anechoic chamber $S_{21}$ transmission setup with LP-400 antennas separated by $4\,\text{m}$ and the target placed $70\,\text{cm}$ ahead of the receiving antenna.}
		\label{fig:transmission_setup}
	\end{figure}

	Two measurement configurations were employed:
	\begin{enumerate}
		\item \emph{Monostatic backscatter RCS (Fig.~\ref{fig:rcs_setup}):} Complex reflection amplitude and phase were measured using co-located transmitting and receiving LP-400 antennas mounted on a common fixture $4\,\text{m}$ from the target.
		\item \emph{Complex Transmission $S_{21}$ (Fig.~\ref{fig:transmission_setup}):} To reconstruct the full transmission matrix $\mathbf{T}$, the antennas were separated by $4\,\text{m}$ (center-to-center), with the target placed $70\,\text{cm}$ in front of the receiving antenna.
	\end{enumerate}
	Co-polarized reflection and transmission components ($xx$, $yy$) were extracted with both antennas vertically polarized while mechanically rotating the sample by $90^\circ$ in-plane. Cross-polarized transmission terms ($xy$, $yx$) were acquired using orthogonal antenna polarizations (vertical/horizontal), whereas cross-polarized reflection terms could not be resolved due to monostatic fixture isolation and dynamic range limits.
	To verify and quantify this frequency-dependent measurement accuracy, radar cross-section (RCS) calibration was performed in the measurement range against a reference metallic cylinder ($12.5\,\text{cm}$ in diameter and $40\,\text{cm}$ in length). The calibration was performed in vertical polarization, aligned with the cylinder axis. Calibrated relative to this reference, the absolute measured backscatter RCS of the $\mathcal{P}\cdot\mathcal{T}\cdot\mathcal{D}$ surface at $550$, $975$, and $1400\,\text{MHz}$ was obtained as $-21.13\,\text{dBsm}$, $-8.4\,\text{dBsm}$, and $-1.5\,\text{dBsm}$, respectively. Comparison against the simulated backscatter response in Fig.~\ref{fig:rcs_experiment} ($\mathrm{RCS}_{yy}$) reveals a discrepancy on the order of $3\,\text{dB}$ at $550\,\text{MHz}$, which improves to $1.4\,\text{dB}$ at $975\,\text{MHz}$ and $0.5\,\text{dB}$ at $1400\,\text{MHz}$, confirming that reduced chamber measurement accuracy at low frequencies
	
	\subsection{Measurement Results and Analysis}
\begin{figure}[htbp]
		\centering
		\subfigure[Reference FR4 structure ($xx$ and $yy$ polarizations).\label{fig:refl_amp_fr4}]{%
			\includegraphics[width=0.85\columnwidth]{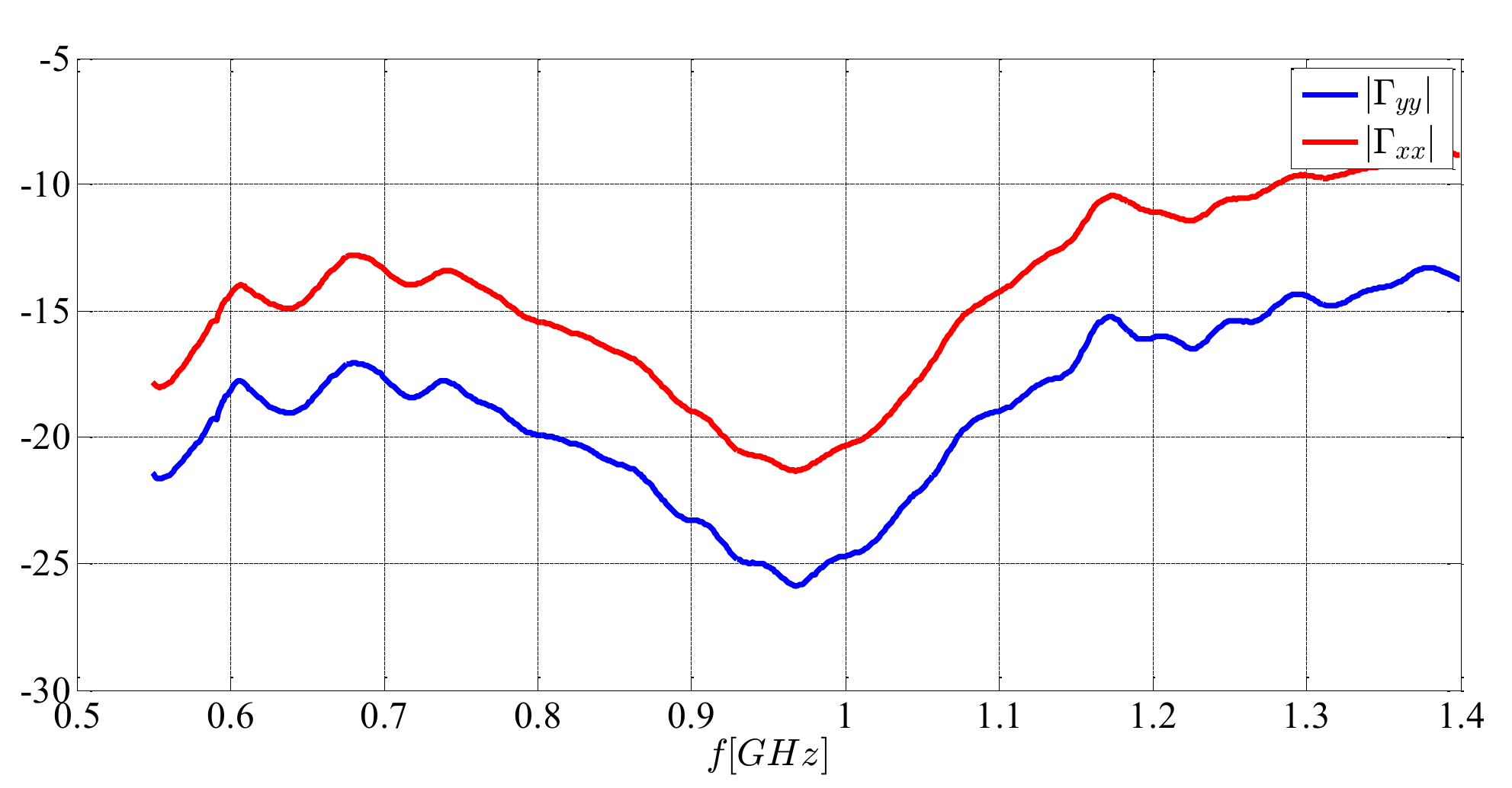}%
		}
		\vspace{0.5em}
		\subfigure[MAGTREX~555 $\mathcal{P}\cdot\mathcal{T}\cdot\mathcal{D}$ scatterer ($xx$ and $yy$ polarizations).\label{fig:refl_amp_magtrex}]{%
			\includegraphics[width=0.85\columnwidth]{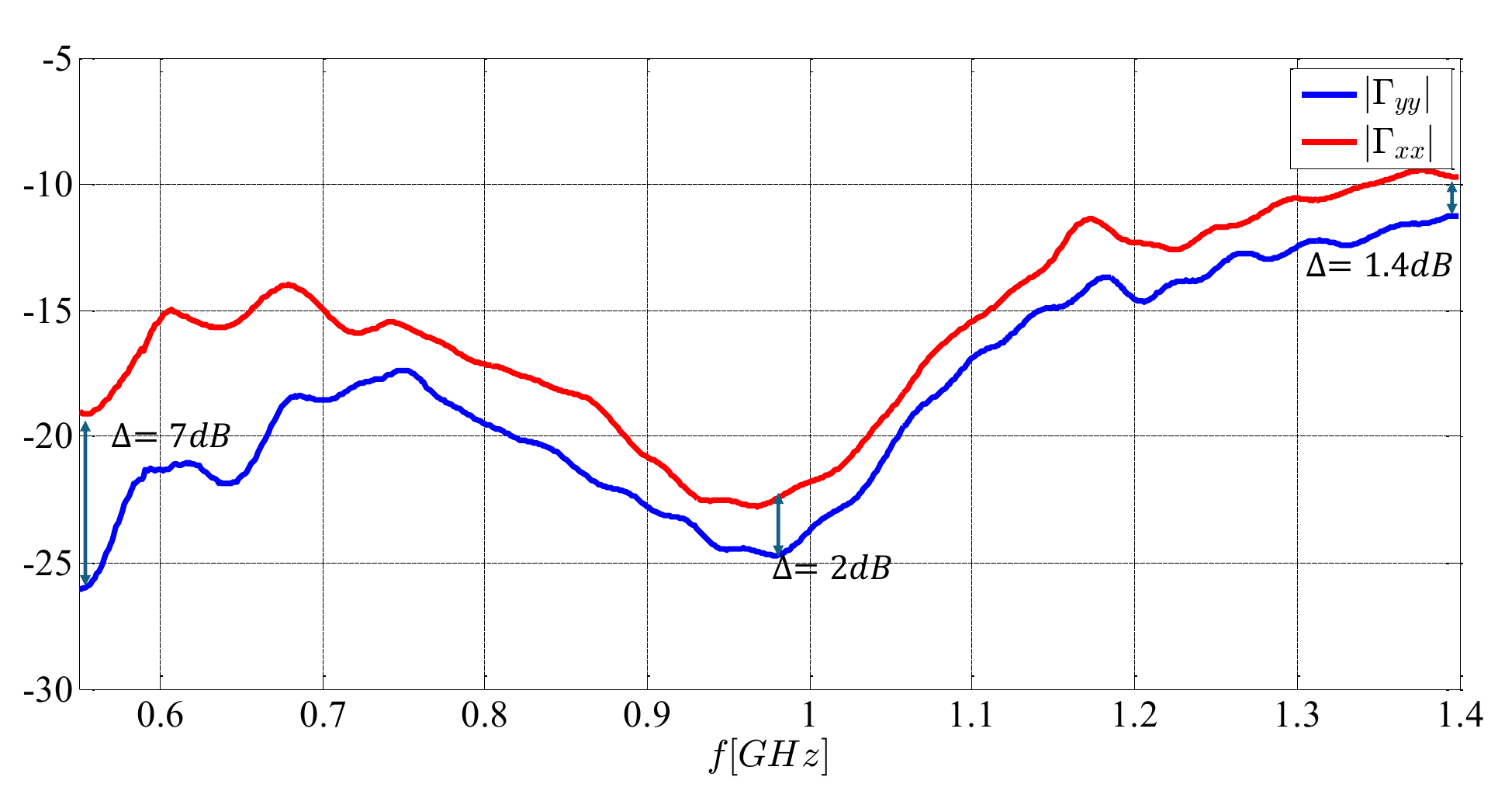}%
		}
		\caption{Measured monostatic reflection amplitudes ($xx$ and $yy$) across $550\text{--}1400\,\text{MHz}$ (a) the FR4 reference and (b) the MAGTREX~555 $\mathcal{P}\cdot\mathcal{T}\cdot\mathcal{D}$ array. For FR4, the measured behavior matches expectations from a corresponding simulated model, showing a $3.5\text{--}5.5\,\text{dB}$ difference across the entire frequency range. For the MAGTREX~555 array, the measured amplitude differences at $550$, $975$, and $1400\,\text{MHz}$ are $7$, $2$, and $1.4\,\text{dB}$, respectively, compared with the simulated differences of $2.8$, $0.5$, and $0.8\,\text{dB}$ shown in  Fig.~\ref{fig:rcs_experiment}.}
		\label{fig:refl_amp}
	\end{figure}

\begin{figure}[htbp]
		\centering
		\subfigure[Reference FR4 structure ($xx$ and $yy$ polarizations).\label{fig:refl_phase_fr4}]{%
			\includegraphics[width=0.85\columnwidth]{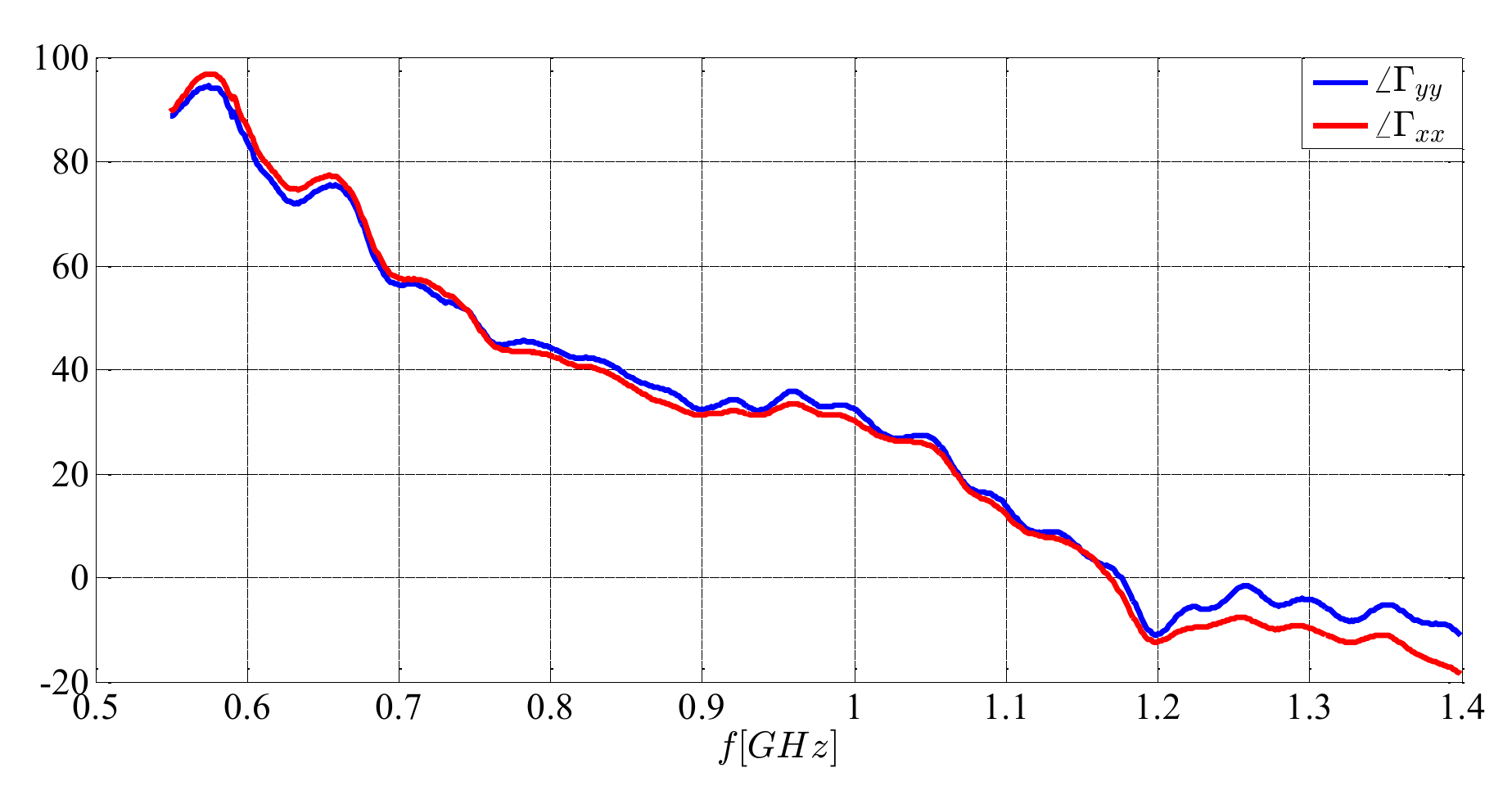}%
		}
		\vspace{0.5em}
		\subfigure[MAGTREX~555 $\mathcal{P}\cdot\mathcal{T}\cdot\mathcal{D}$ scatterer ($xx$ and $yy$ polarizations).\label{fig:refl_phase_magtrex}]{%
			\includegraphics[width=0.85\columnwidth]{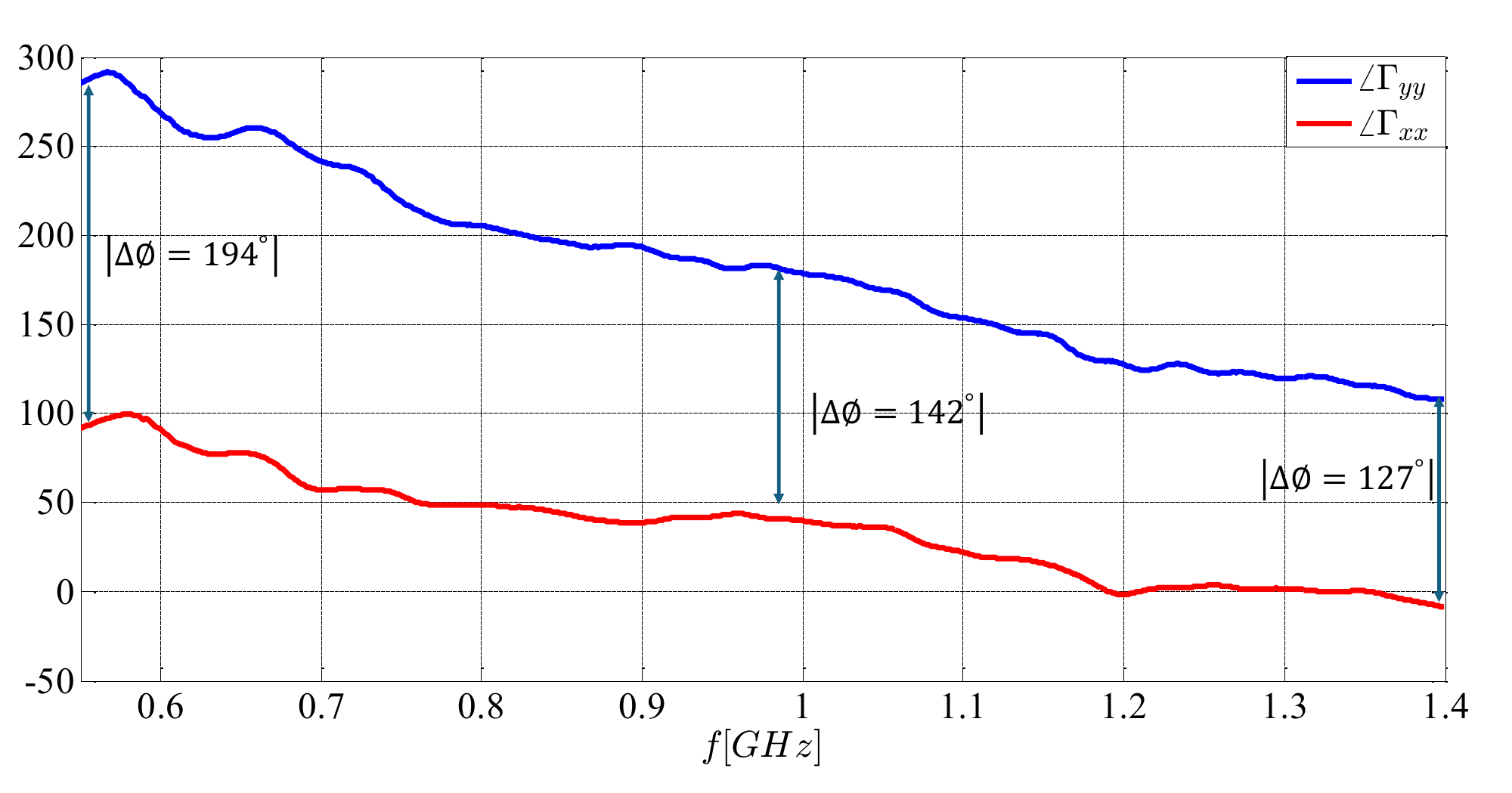}%
		}
		\caption{Measured monostatic reflection phases ($xx$ and $yy$) across $550\text{--}1400\,\text{MHz}$, contrasting the identical phase response across both polarizations over the entire range for (a) FR4 against the anticipated $180^\circ$ phase difference of (b) MAGTREX~555 $\mathcal{P}\cdot\mathcal{T}\cdot\mathcal{D}$. At the marked frequencies of $550$, $975$, and $1400\,\text{MHz}$, the measured phase differences are $194^\circ$, $142^\circ$, and $127^\circ$, respectively, compared with the simulated expectations of $160.9^\circ$, $132.5^\circ$, and $123^\circ$ shown in Fig.~\ref{fig:rcs_experiment}.}
		\label{fig:refl_phase}
	\end{figure}

	Figures~\ref{fig:refl_amp} and~\ref{fig:refl_phase} compare the measured monostatic co-polarized reflection amplitudes and phases of the MAGTREX~555 prototype and FR4 reference across $550\text{--}1400\,\text{MHz}$. In terms of amplitude, both structures follow similar frequency trends, with the FR4 reference exhibiting an amplitude difference of  $3.5-5.5\,\text{dB}$ across the entire range, whereas the MAGTREX~555 prototype shows a higher discrepancy at the lower end of the range, attributable to both material imbalance and reduced chamber measurement accuracy. The simulated reflection difference between the two orthogonal polarizations for the MAGTREX~555 prototype is $2.8\,\text{dB}$, $0.5\,\text{dB}$, and $0.8\,\text{dB}$ at $550$, $975$, and $1400\,\text{MHz}$, respectively, whereas the corresponding measured differences are $7\,\text{dB}$, $2\,\text{dB}$, and $1.4\,\text{dB}$. Notably, the discrepancy in this amplitude difference between the two polarizations progressively diminishes as frequency increases, with the pronounced deviation at the lower end of the range attributed to measurement error.
	
	In terms of phase, however, the two structures diverge decisively: whereas the FR4 reference yields identical $xx$ and $yy$ reflection phases across the entire range, the MAGTREX~555 prototype sustains a polarization phase difference close to $180^\circ$ across the range, corroborating the predicted $\mathcal{P}\cdot\mathcal{T}\cdot\mathcal{D}$ phase signature and aligning closely with the simulated trends in Fig.~\ref{fig:rcs_experiment}.
	
\begin{figure}[htbp]
		\centering
		\includegraphics[width=0.85\columnwidth]{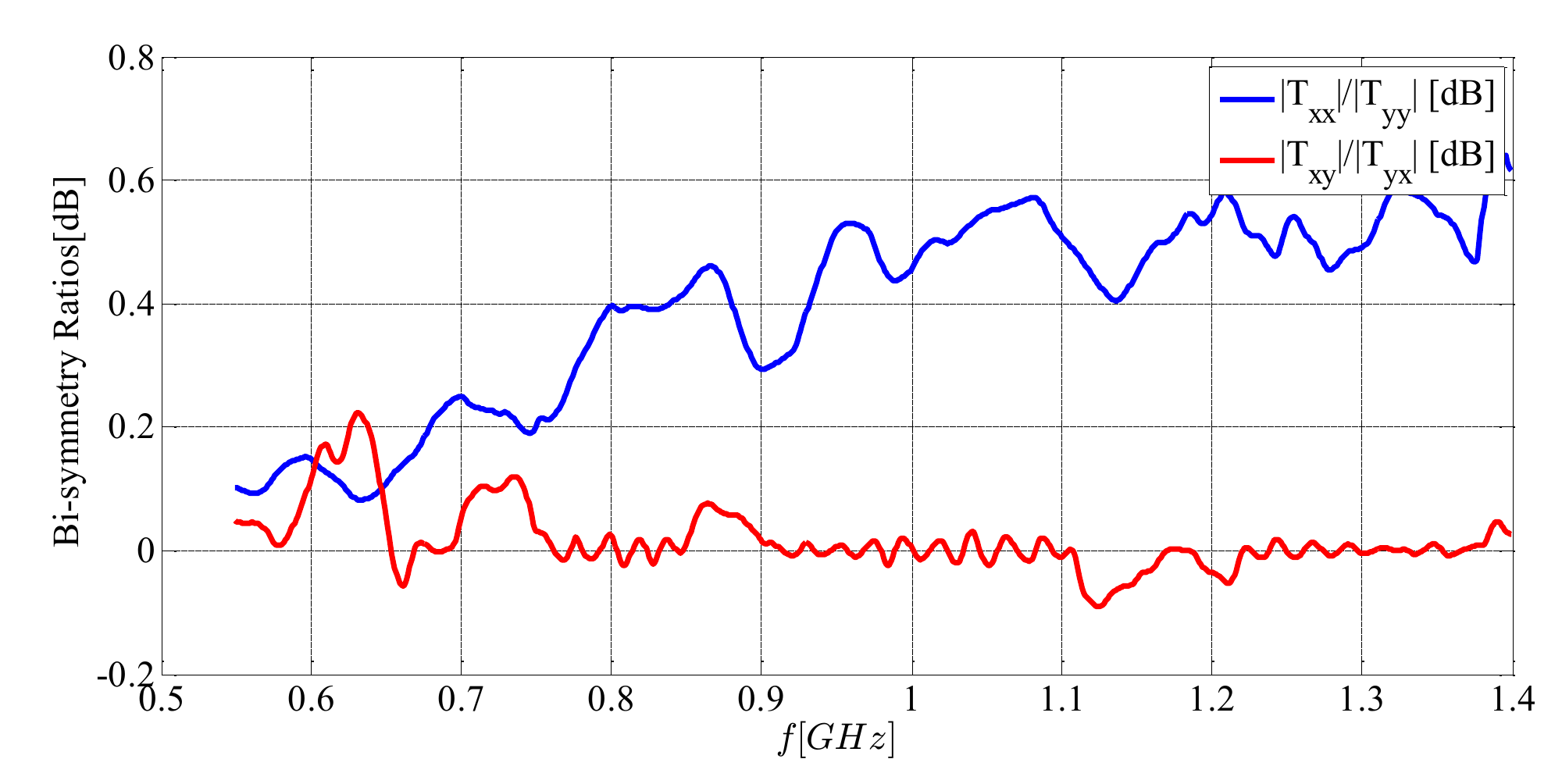}
		\caption{Measured bi-symmetry transmission amplitude ratios, $20\log_{10}(|T_{xx}|/|T_{yy}|)$ and $20\log_{10}(|T_{xy}|/|T_{yx}|)$, for the MAGTREX~555 $\mathcal{P}\cdot\mathcal{T}\cdot\mathcal{D}$ array across $0.55\text{--}1.4\,\text{GHz}$. The cross-polarized ratio remains close to $0\,\text{dB}$ across the range, while the co-polarized ratio gradually increases and remains below $0.9\,\text{dB}$.}
		\label{fig:trans_ratios}
	\end{figure}

\begin{figure}[htbp]
		\centering
		\includegraphics[width=0.85\columnwidth]{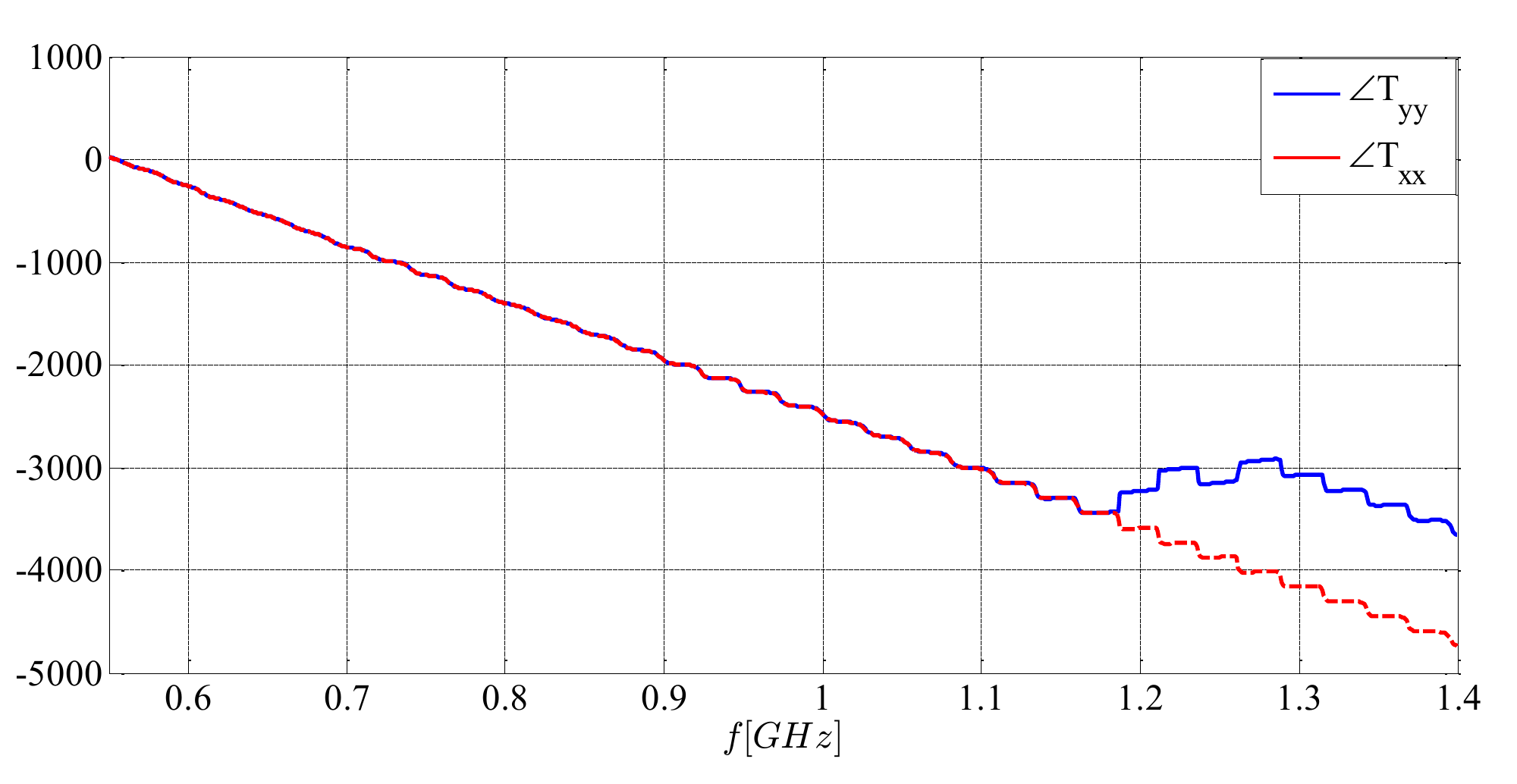}
		\caption{Measured unwrapped co-polarized transmission phases ($\angle T_{xx}$ and $\angle T_{yy}$) of the MAGTREX~555 $\mathcal{P}\cdot\mathcal{T}\cdot\mathcal{D}$ array across $0.55\text{--}1.4\,\text{GHz}$. The two curves exhibit virtually identical phase progression across the majority of the range ($0.55\text{--}1.18\,\text{GHz}$).}
		\label{fig:trans_phase_co}
	\end{figure}

\begin{figure}[htbp]
		\centering
		\includegraphics[width=0.85\columnwidth]{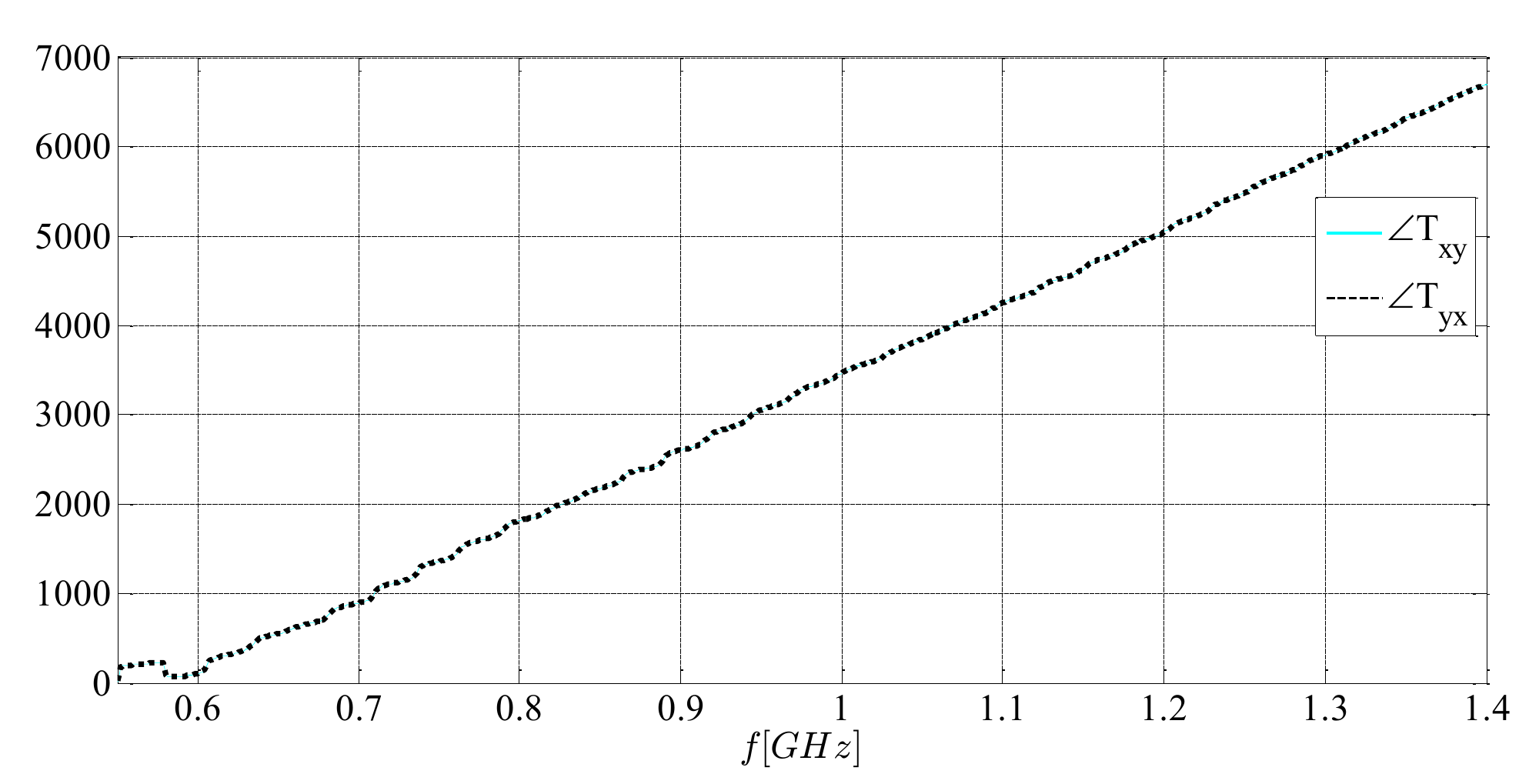}
		\caption{Measured unwrapped cross-polarized transmission phases ($\angle T_{xy}$ and $\angle T_{yx}$) of the MAGTREX~555 $\mathcal{P}\cdot\mathcal{T}\cdot\mathcal{D}$ array across $0.55\text{--}1.4\,\text{GHz}$. The two curves exhibit virtually identical phase progression across the entire range, confirming the symmetry of the cross-polarized transmission components.}
		\label{fig:trans_phase_cross}
	\end{figure}

	Turning to the transmission measurements, the transmission matrix $\mathbf{T}$ was reconstructed from the measured $S_{21}$ parameters. As shown in Fig.~\ref{fig:trans_ratios}, the cross-polarized amplitude ratio $20\log_{10}(|T_{xy}|/|T_{yx}|)$ remains close to $0\,\text{dB}$ (within approximately $-0.05\,\text{dB}$ to $0.1\,\text{dB}$) across the full $0.55\text{--}1.4\,\text{GHz}$ range, whereas the co-polarized ratio $20\log_{10}(|T_{xx}|/|T_{yy}|)$ increases gradually from about $0.1\,\text{dB}$ at $0.55\,\text{GHz}$ to just under $0.9\,\text{dB}$ at higher frequencies - well within measurement uncertainty.The corresponding co-polarized ($T_{xx}$, $T_{yy}$) and cross-polarized ($T_{xy}$, $T_{yx}$) phases (Figs.~\ref{fig:trans_phase_co} and~\ref{fig:trans_phase_cross}, with FR4 omitted for brevity) closely track one another: the cross-polarized phases agree across the entire range, whereas the co-polarized phases match closely up to $\approx 1.18\,\text{GHz}$, with the divergence at the upper range edge attributed to material nonidealities. Together, these results confirm a bi-symmetric transmission matrix. Moreover, the cross-to-co-polarized transmission ratio increases from approximately $-20\,\text{dB}$ at the lower range edge to $-5\,\text{dB}$ at higher frequencies as the geometric asymmetry becomes electrically more pronounced (omitted for brevity).
	Overall, despite its nominal $500\,\text{MHz}$ rating, MAGTREX~555 supports broadband $\mathcal{P}\cdot\mathcal{T}\cdot\mathcal{D}$ scattering behavior well into the UHF band.
	
	\section{Conclusions}\label{sec:conclusions}
	In this work, we have emulated the unique scattering constraints of $\mathcal{P}\cdot\mathcal{T}\cdot\mathcal{D}$ screens through equivalent homogeneous constitutive parameters specialized to an array of thin, electromagnetically balanced strips. Such homogenized realizations offer a structurally simpler alternative to the original $\mathcal{P}\cdot\mathcal{T}\cdot\mathcal{D}$ symmetric configurations. A comprehensive analytical model was developed and validated against full-wave simulations. The proposed strip array demonstrates a physically realizable, ultrathin screen (as compared, e.g., with conventional AMCs) using commercially available materials for broadband operation across the UHF frequency range. A prototype of the proposed design was fabricated and experimentally characterized, demonstrating close agreement with theoretical and numerical predictions. These findings open new avenues for a range of low-frequency applications, including direction-of-arrival retrieval and RCS reduction.
	\appendices
	\section{Equivalent-Ellipse Modeling and Sensitivity Analysis of the Homogenized Strip Array}
	\label{app:ellipse_analysis}
	
	In the homogenization model of the periodic rectangular strip array ($w = 20\,\mathrm{mm}$, $h = 6.6\,\mathrm{mm}$, $\epsilon_r = \mu_r = 6$), the transverse electric polarizability is evaluated in a closed form using an equivalent elliptical cylinder of lateral width $w_{\mathrm{ell}}$ and depth $h_{\mathrm{ell}}$, while the longitudinal magnetic polarizability of any uniform cylindrical scatterer of cross-sectional area $A$ is exact:
	\begin{equation}
		\begin{aligned}
			\frac{\alpha_{ee,\mathrm{static}}^{yy}}{\epsilon_0} &= A_{\mathrm{ell}} \frac{\epsilon_r - 1}{1 + L_w (\epsilon_r - 1)}, \\
			\frac{\alpha_{mm,\mathrm{static}}^{xx}}{\mu_0} &= A (\mu_r - 1),
		\end{aligned}
		\label{eq:app_polarizabilities}
	\end{equation}
	where $A_{\mathrm{ell}} = (\pi/4) w_{\mathrm{ell}} h_{\mathrm{ell}}$ and $L_w = h_{\mathrm{ell}} / (w_{\mathrm{ell}} + h_{\mathrm{ell}})$ are the cross-sectional area and transverse depolarization factor of the equivalent ellipse, and $A$ denotes the cross-sectional area governing the axial magnetic response. Because zero demagnetization factor holds identically for any uniform cross-section, $\alpha_{mm,\mathrm{static}}^{xx}$ strictly depends on $A$ and is independent of the cross-sectional shape. For any self-consistent single-ellipse representation (e.g., \eqref{eq:polarizability_parameters}--\eqref{eq:magnetic_polarizability}), $A = A_{\mathrm{ell}}$; the specific choices of $(w_{\mathrm{ell}}, h_{\mathrm{ell}})$ and $A$ for each candidate formulation are detailed below.
	
	To relate \eqref{eq:app_polarizabilities} directly to the array reflection, we define the collective polarizabilities $\alpha_{ee,\mathrm{collective}}^{yy} = \alpha_{ee}^{yy}/(1 - \alpha_{ee}^{yy}\beta_e)$ and $\alpha_{mm,\mathrm{collective}}^{xx} = \alpha_{mm}^{xx}/(1 - \alpha_{mm}^{xx}\beta_m)$, where $\beta_e = A'\sum_{n=1}^{\infty} H_1^{(2)}(k_0 n d)/(nd)$ and $\beta_m = B'\sum_{n=1}^{\infty} H_0^{(2)}(k_0 n d)$ are the electric and magnetic lattice interaction constants. Substituting \eqref{eq:Zsyymxx} into \eqref{eq:ref_yy} cancels the radiation terms $-\eta_0/2$ and $-1/(2\eta_0)$ identically (via $\omega\eta_0 = k_0/\epsilon_0$ and $\omega/\eta_0 = k_0/\mu_0$), yielding
	\begin{equation}
		R_{yy} = \jmath\,\frac{k_0}{2d}\left(\frac{\alpha_{mm,\mathrm{collective}}^{xx}}{\mu_0} - \frac{\alpha_{ee,\mathrm{collective}}^{yy}}{\epsilon_0}\right).
		\label{eq:app_Ryy_compact}
	\end{equation}
	Equation~\eqref{eq:app_Ryy_compact} shows that the transverse electric response partially cancels the dominant longitudinal magnetic response. Furthermore, in the subwavelength regime ($k_0 d \ll 1$), longitudinal magnetic coupling between parallel strips is negligible ($\alpha_{mm,\mathrm{collective}}^{xx} \approx \alpha_{mm,\mathrm{static}}^{xx}$), whereas electrostatic dipole--dipole coupling along $\widehat{\mathbf{y}}$ remains finite and amplifies $\alpha_{ee,\mathrm{collective}}^{yy}$ above $\alpha_{ee,\mathrm{static}}^{yy}$ in dense arrays. Consequently, any systematic overestimation of $\alpha_{ee,\mathrm{static}}^{yy}$ is magnified by mutual coupling and leads to excessive cancelation in \eqref{eq:app_Ryy_compact}.
	
	\subsection{Candidate Equivalent-Ellipse Formulations}
	
	Because the internal electrostatic field of a dielectric rectangle is nonuniform near its $90^\circ$ corners, no exact closed-form expression exists for its transverse polarizability at arbitrary $\epsilon_r$. Mapping the strip to an equivalent ellipse provides \eqref{eq:app_polarizabilities} but offers only two degrees of freedom ($w_{\mathrm{ell}}, h_{\mathrm{ell}}$) to match three physical strip invariants: cross-sectional area $wh = 132\,\mathrm{mm}^2$, lateral width $w$ (which sets the filling ratio $w/d$ and inter-strip air gap $d - w$), and aspect ratio $w/h$. Preserving two invariants at a time defines three parameter-free models (Table~\ref{tab:ellipse_comparison}), benchmarked against CST across $0.55\text{--}1.40\,\mathrm{GHz}$ and $w/d \in [0.20, 0.80]$:
	
	\begin{enumerate}
		\item \textbf{Model~1 (Inscribed; Fixed $w$ and $w/h$):} Setting $w_{\mathrm{ell}} = w$ and $h_{\mathrm{ell}} = h$ preserves the air gap $d - w$ and aspect ratio but reduces the ellipse area to $A_{\mathrm{ell}} = (\pi/4)wh = 103.7\,\mathrm{mm}^2$ ($21.5\%$ below $wh$). To give this baseline its best possible accuracy against CST, the magnetic response is evaluated using the full strip area $A = wh = 132.0\,\mathrm{mm}^2$ ($\alpha_{mm,\mathrm{static}}^{xx}/\mu_0 = 660\,\mathrm{mm}^2$)—since setting $A = A_{\mathrm{ell}}$ would discard the $21.5\%$ of the dominant magnetic volume and severely underestimate $|R_{yy}|$ at the cost of introducing a geometrically inconsistent hybrid model ($A \neq A_{\mathrm{ell}}$) between the electric and magnetic responses.
		
		\item \textbf{Model~2 (Equal-Area, Fixed $w/h$):} Scaling both axes by $\sqrt{4/\pi} \approx 1.13$ yields a single consistent equal-area elliptical cylinder ($A = A_{\mathrm{ell}} = wh = 132.0\,\mathrm{mm}^2$) at fixed $L_w = 0.248$ but stretches the scatterer laterally to $w_{\mathrm{ell}} = 22.57\,\mathrm{mm} > w$. This narrows the inter-strip clearance (halving the $5\,\mathrm{mm}$ gap at $w/d = 0.80$ and causing geometric overlap for $w/d > \sqrt{\pi/4} \approx 0.886$) while boosting $\alpha_{ee,\mathrm{static}}^{yy}/\epsilon_0$ by $+27.3\%$ relative to Model~1 (to $2.23\,wh$). Through \eqref{eq:app_Ryy_compact}, this overestimation causes excessive cancelation against the magnetic response and underestimates $|R_{yy}|$.
		
		\item \textbf{Model~3 (Equal-Area, Fixed $w$):} Conserving both area ($A = A_{\mathrm{ell}} = wh = 132.0\,\mathrm{mm}^2$) and lateral width ($w_{\mathrm{ell}} = w$) uniquely sets $h_{\mathrm{ell}} = (4/\pi)h = 8.40\,\mathrm{mm}$. Both $\alpha_{ee,\mathrm{static}}^{yy}$ and $\alpha_{mm,\mathrm{static}}^{xx}$ follow consistently from a single elliptical cylinder ($20.00 \times 8.40\,\mathrm{mm}$, as adopted in the main text) with no hybrid geometry. Physically, because the strips are closely spaced along $\widehat{\mathbf{y}}$ yet bounded by free space along the normal axis, absorbing the rectangular corner area into the depth preserves the exact inter-strip gap $d - w$ while keeping the layer deeply subwavelength ($h_{\mathrm{ell}} \le 0.039\lambda_0$). Simultaneously, the larger $h_{\mathrm{ell}}$ raises $L_w$ to $0.296$, moderating $\alpha_{ee,\mathrm{static}}^{yy}/\epsilon_0$ down to $2.02\,wh$ and correcting the over-cancelation of Model~2 without empirical fitting parameters.
	\end{enumerate}
	
	\begin{table*}[!t]
		\centering
		\setlength{\tabcolsep}{4pt}
		\caption{Geometric Parameters and Relative Reflection Error Statistics ($\Delta R$ from \eqref{eq:rel_error}) Across $0.55\text{--}1.40\,\mathrm{GHz}$ for the Three Equivalent-Ellipse Models ($A = wh = 132.0\,\mathrm{mm}^2$ in all cases)}
		\label{tab:ellipse_comparison}
		\renewcommand{\arraystretch}{1.25}
		\begin{tabular}{lcccc|cc|cc}
			\hline\hline
			& & & & & \multicolumn{2}{c|}{\textbf{Operating Point ($w/d = 0.625$)}} & \multicolumn{2}{c}{\textbf{Global Map ($w/d \in [0.2, 0.8]$)}} \\
			\textbf{Model} & $w_{\mathrm{ell}} \times h_{\mathrm{ell}}$ [mm] & $A_{\mathrm{ell}}$ [$\mathrm{mm}^2$] & $L_w$ & $\alpha_{ee,\mathrm{static}}^{yy}/\epsilon_0$ [$\mathrm{mm}^2$] & \textbf{Mean [\%]} & \textbf{Median [\%]} & \textbf{Mean [\%]} & \textbf{Median [\%]} \\
			\hline
			1. Inscribed & $20.00 \times 6.60$ & $103.7$ & $0.248$ & $231.4$ & $11.04$ & $10.54$ & $11.40$ & $10.31$ \\
			2. Equal-area, fixed $w/h$ & $22.57 \times 7.45$ & $132.0$ & $0.248$ & $294.6$ & $20.59$ & $20.31$ & $20.28$ & $20.10$ \\
			\textbf{3. Equal-area, fixed $w$} & $\mathbf{20.00 \times 8.40}$ & $\mathbf{132.0}$ & $\mathbf{0.296}$ & $\mathbf{266.2}$ & $\mathbf{10.96}$ & $\mathbf{9.85}$ & $\mathbf{12.18}$ & $\mathbf{11.33}$ \\
			\hline\hline
		\end{tabular}
	\end{table*}
	
	\begin{figure}[!t]
		\centering
		\includegraphics[width=0.95\columnwidth]{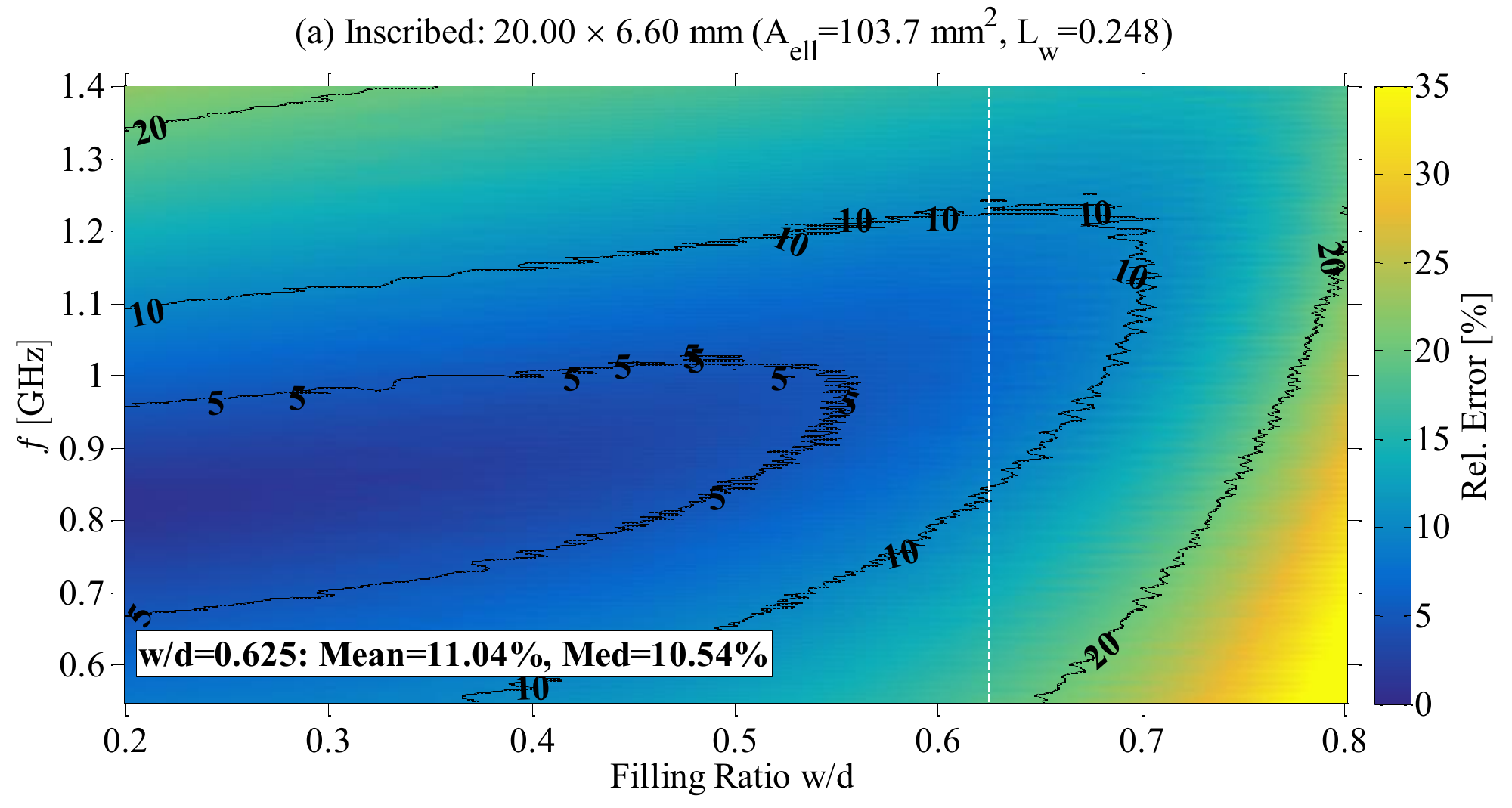}\\[-2pt]
		{\footnotesize (a)}\\[6pt]
		\includegraphics[width=0.95\columnwidth]{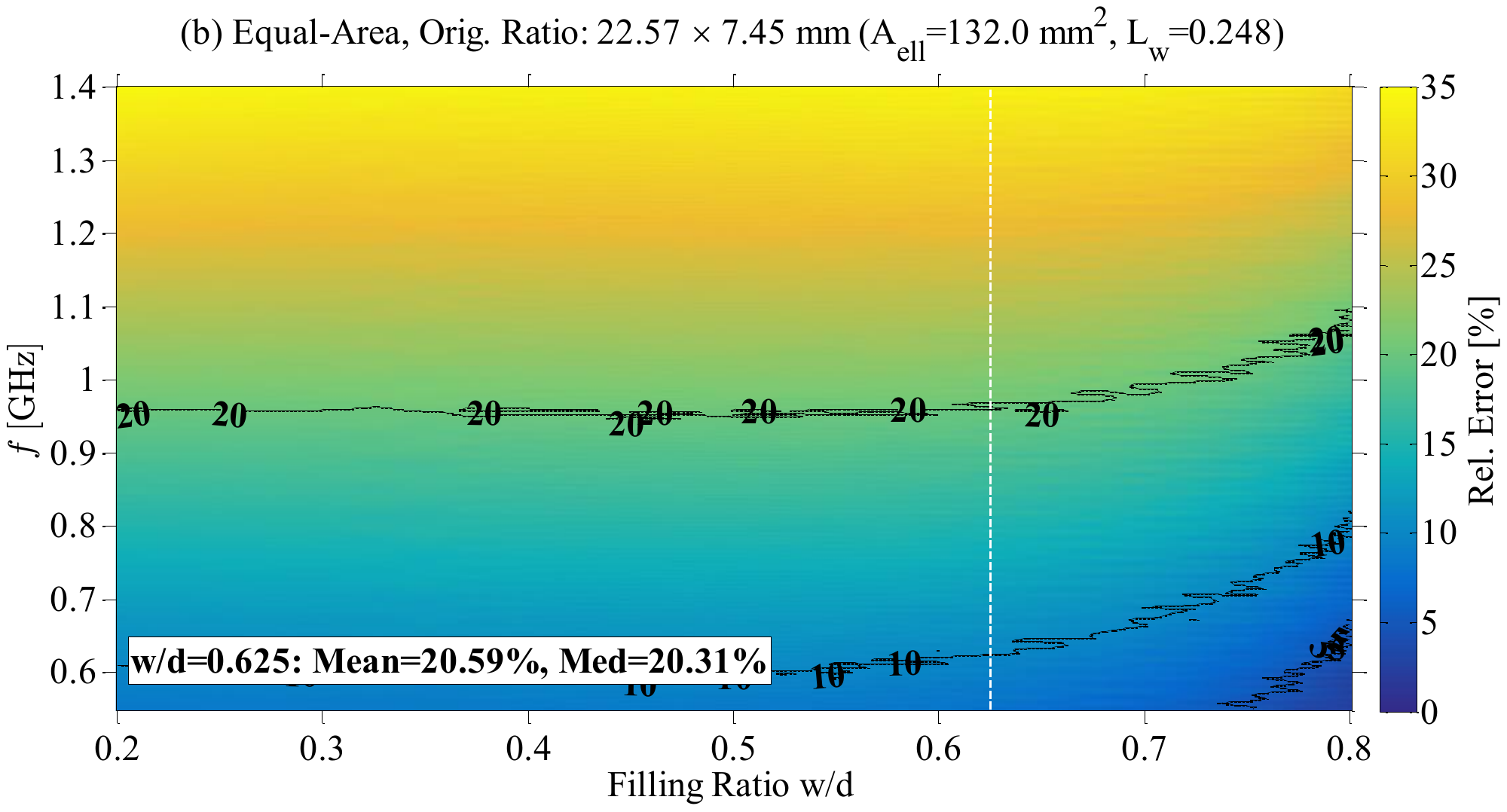}\\[-2pt]
		{\footnotesize (b)}\\[6pt]
		\includegraphics[width=0.95\columnwidth]{case3.pdf}\\[-2pt]
		{\footnotesize (c)}
		\caption{Relative complex reflection error $\Delta R$ [\%], defined in \eqref{eq:rel_error}, between the homogenized model and CST across $0.55\text{--}1.40\,\mathrm{GHz}$ and $w/d$, plotted on a shared color scale for (a) Model~1 ($20.00 \times 6.60\,\mathrm{mm}$), (b) Model~2 ($22.57 \times 7.45\,\mathrm{mm}$), and (c) Model~3 ($20.00 \times 8.40\,\mathrm{mm}$, corresponding to Fig.~\ref{fig:error_2d}). The vertical dashed white line marks the experimental MAGTREX~555 prototype operating point ($d = 32\,\mathrm{mm}$, $w/d = 0.625$).}
		\label{fig:ellipse_error_maps}
	\end{figure}
	
	\subsection{Quantitative Comparison and Physical Interpretation}
	
	Using the relative complex reflection error $\Delta R$ defined in \eqref{eq:rel_error}, Fig.~\ref{fig:ellipse_error_maps} and Table~\ref{tab:ellipse_comparison} compare all three formulations on a shared color scale, reproducing the baseline map of Fig.~\ref{fig:error_2d}), highlighting three key findings:
	\begin{itemize}
		\item \textbf{Over-Cancelation in Model~2:} Retaining $L_w = 0.248$ at full area nearly doubles both the operating-point and global errors ($\approx 20\%$, Fig.~\ref{fig:ellipse_error_maps}(b)), confirming the amplified cancelation predicted by \eqref{eq:app_Ryy_compact}.
		
		\item \textbf{Self-Consistency of Model~3:} Even when benchmarked against this best-case hybrid version of Model~1 ($A = wh \neq A_{\mathrm{ell}}$) (Fig.~\ref{fig:ellipse_error_maps}(a)), Model~3 (Fig.~\ref{fig:ellipse_error_maps}(c)) achieves the lowest operating-point error ($10.96\%$ mean, $9.85\%$ median at $w/d = 0.625$) while maintaining comparable global accuracy. From a design standpoint, accuracy at the experimental operating point is prioritized over the global map average, which equally weights extreme sparse and dense filling ratios outside the fabricated geometry. Whereas Model~1 is motivated by matching the outer dimensions of the thin rectangular strip, where its $21.5\%$ area deficit offsets its low $L_w$ within a hybrid geometry, Model~3 represents both electric and magnetic responses with a single equal-area, width-preserving elliptical cylinder.
		
		\item \textbf{Dynamic Error Floor:} The predominantly horizontal contours across $w/d \in [0.20, 0.65]$ in Fig.~\ref{fig:ellipse_error_maps} show that the residual $\sim 10\%$ error is governed by frequency rather than inter-strip proximity. Inside MAGTREX~555 ($n = \sqrt{\epsilon_r\mu_r} = 6$), the internal wavelength shrinks to $\lambda_{\mathrm{mat}} \approx 35.7\,\mathrm{mm}$ at $1.40\,\mathrm{GHz}$, so $w \approx 0.56\lambda_{\mathrm{mat}}$. Above $\approx 1\,\mathrm{GHz}$, internal phase variation and higher-order multipole excitation within the strip set the accuracy floor of any frequency-independent quasistatic ellipse model.
	\end{itemize}
	
	Accordingly, Model~3 ($w_{\mathrm{ell}} = w$, $h_{\mathrm{ell}} = (4/\pi)h$) provides the most physically consistent, parameter-free formulation, attaining sub-$10\%$ median accuracy at the experimental operating point across a $>2.5:1$ bandwidth.

\end{document}